\documentclass[11pt,a4paper]{article}

\usepackage[american]{babel}
\usepackage[margin=2.5cm]{geometry}
\usepackage{mathptmx,amsmath,amssymb,amsthm,mathtools}
\usepackage{natbib,booktabs,enumitem,microtype,array}
\usepackage{xcolor}
\usepackage{tikz}

\usetikzlibrary{shapes.misc}
\usepackage[colorlinks=true,allcolors=black]{hyperref}
\bibpunct{(}{)}{;}{a}{}{,}
\setlist{leftmargin=1.6em,itemsep=3pt,topsep=4pt}
\numberwithin{equation}{section}

\theoremstyle{plain}
\newtheorem{theorem}{Theorem}[section]

\newtheorem{corollary}[theorem]{Corollary}

\theoremstyle{definition}
\newtheorem{assumption}[theorem]{Assumption}
\newtheorem{example}[theorem]{Example}
\theoremstyle{remark}
\newtheorem{remark}[theorem]{Remark}

\newcommand{\E}{\mathbb E}
\newcommand{\Prob}{\mathbb P}
\newcommand{\R}{\mathbb R}
\newcommand{\Ind}{\mathbf 1}
\newcommand{\indep}{\perp\!\!\!\perp}

\newcommand{\nbhd}{\mathcal N}
\DeclareMathOperator{\Var}{Var}
\DeclareMathOperator{\Cov}{Cov}
\DeclareMathOperator{\diag}{diag}
\DeclareMathOperator{\expit}{expit}

\title{\bfseries Bootstrap-Free Inference for Clone--Censor--Weight Analyses}
\author{Tobias Lindhardt Overgaard\thanks{Department of Mathematics, Aarhus University, Denmark. Email: \texttt{\{tlo,jan\}@math.au.dk}.} \and Jan Pedersen\footnotemark[1]}
\date{December 22, 2026}

\begin{document}
\maketitle

\begin{abstract}
In large observational studies, refitting the weight models in every
bootstrap sample can dominate the cost of a clone--censor--weight (CCW)
analysis. We show how to obtain standard errors for estimated risk
differences and risk ratios from a single fit of these models. The
calculation relies on expressing each strategy-specific hazard as a ratio
of weighted means. We use a change of measure to establish this
representation and to characterize the distribution induced by CCW
weighting, allowing for competing events. We give a necessary and
sufficient positivity condition for the cumulative weight to define a
probability measure and characterize what weighting recovers when
positivity fails. Under positivity, the risks are determined by the
observed-data law. Consistency and sequential exchangeability give them a
causal interpretation. Combining the estimating equations for the hazards
and the weight models, we obtain the joint influence function of the
estimated risks and a consistent sandwich estimator of their covariance
matrix. The estimator accounts for dependence between clones and for
weight estimation in weighted discrete-time Kaplan--Meier and
Aalen--Johansen analyses. For logistic weight models, under regularity
conditions, we establish first-order agreement between the sandwich and
the ideal bootstrap covariance. With a fixed number of resamples, Monte
Carlo variation in a bootstrap standard error persists as the cohort
grows. For a risk difference with positive asymptotic variance, the 
relative standard deviation of the bootstrap standard error is approximately $5\%$ at $200$ resamples.
\end{abstract}


\section{Introduction}\label{sec:introduction}

A standard error can be the most expensive part of a clone--censor--weight
(CCW) analysis. In a review of 113 observational studies using CCW, 88
obtained confidence intervals by the nonparametric bootstrap
\citep{manzanilla2026}. Each resample typically requires fitting every
weight model again. In large cohorts, the cost can limit the number of
resamples, particularly when investigators repeat the analysis for several
treatment windows or model specifications. Our goal is to compute the
standard error of an estimated risk difference from the original fit
alone. How closely can it approximate the standard error we would obtain
with an unlimited number of bootstrap resamples?

To answer this question, we need to understand how the weights enter the
two risk estimates. Consider two strategies for patients with lung cancer.
One requires surgery within two months of diagnosis and the other rules
out surgery for six months. We wish to compare one-year mortality under
these strategies. In a target trial, patients would be assigned to a
strategy at diagnosis and followed from that date \citep{hernan2016}. In
an observational study, a patient who has yet to undergo surgery may
initially be following either strategy. CCW represents both possibilities
by creating a copy, or clone, of each eligible patient for each strategy
at diagnosis \citep{cain2010,maringe2020}. Investigators censor a clone
when the observed treatment history becomes incompatible with its strategy
and use inverse probability weights to adjust for the resulting selection.

The two-month deadline leaves a question open. For a patient with a given
baseline history, what is the probability of surgery in the first month?
If mortality depends on the timing of surgery, the answer matters for the
risk under the strategy. While both surgery and deferral are admissible,
the usual CCW weights retain the observed probability of surgery given the
patient's history \citep{websterclark2024,meah2026}. At the deadline, the
strategy requires surgery for patients still alive and untreated.

For each strategy, we estimate the hazard of death in the first month by
dividing the weighted number of deaths by the weighted number of patients
at risk. A patient who dies without surgery in that month contributes the
same death to both numerators, generally with different weights. Under the
surgery strategy, both actions are admissible, so the treatment factor in
the weight is one. Under the no-surgery strategy, deferral is required, so
the factor is the reciprocal of the probability of deferral given the
patient's history.

How do these different weights translate into one-year mortality risks?
Our first aim is to characterize the risks that CCW weighting targets and
to establish when they have a causal interpretation. Our second is to
derive standard errors for the estimated risk difference and risk ratio.
Since the same death can contribute to both risk estimates, we must
account for their covariance as well as for the effect of estimating the
weights.

In Section~\ref{sec:setup} we use a change of measure to show how the
weights alter the distribution of the patient record one interval at a
time. We build on the framework of \citet{meah2026} and allow for
competing events. We show that the cumulative weight defines a probability
measure if and only if a positivity condition holds. When positivity
fails, weighting recovers precisely the part of the g-formula distribution
that is absolutely continuous with respect to the observed-data law. Under
positivity alone, each type-specific hazard under the weighted law is a
ratio of weighted means, as in the surgery example. These hazards
determine the risks. Consistency and sequential exchangeability then give
the risks a causal interpretation.

Section~\ref{sec:estimation} uses this representation to estimate risks on
a fixed time grid. With a single event type, the estimated risk is one
minus the weighted Kaplan--Meier survival estimate. With competing events,
it is the weighted Aalen--Johansen estimate of cumulative incidence. We
consider two ways of estimating the adherence probabilities. We either
derive them from a treatment model fitted to the original records or
estimate them directly in the risk sets of the clones assigned to each
strategy. Both approaches use a common censoring model.

To see why fitting these models matters for inference, return to the
surgery example. If a patient remains untreated at the deadline, we censor
the clone assigned to surgery. The decision to defer surgery nevertheless
contributes to the fit of the model used to weight patients who undergo
surgery at the deadline. Clustering on the individual while treating the
fitted weights as fixed accounts for the covariance due to shared
observations but omits this contribution through the fitted weights.

In Section~\ref{sec:theory} we combine the estimating equations for the
weighted hazards with those for the weight models
\citep{robins1995,stefanski2002}. We derive the joint influence function
of the two estimated risks and a consistent sandwich estimator of their
covariance matrix. The calculation combines both clones in one influence
vector per individual. Correcting for weight estimation requires solving
one linear system whose dimension is the number of parameters in the
weight models. The resulting covariance matrix gives standard errors for
both the risk difference and the risk ratio. Related analytical
corrections have been studied for point treatments
\citep{jiang2017,dengwang2025,zhang2025} and for sequential trial
emulation without grace periods \citep{karim2026}.

For a single event type, \citet{meah2026} establish asymptotic normality
and bootstrap consistency in distribution. Convergence in distribution alone does not ensure
convergence of second moments \citep{hahnliao2021}. We therefore compare
the sandwich directly with the ideal bootstrap covariance, the conditional
covariance of the risk estimates $\widehat R^*$ obtained by resampling
individuals with both clones and refitting the weight models. For logistic
weight models, under the conditions of Theorem~\ref{prop:ideal}, we show that,
for almost every sequence of records,
\begin{equation*}
    \bigl\lVert n\Cov^*(\widehat R^*)-\widehat V\bigr\rVert=O(n^{-1/2}),
\end{equation*}
where $n$ is the number of individuals and $\widehat V/n$ is the sandwich
estimate of the covariance matrix of the two estimated risks. The key
observation is that $\widehat V$ is exactly the conditional covariance of the
linear term in the expansion of $\sqrt n(\widehat R^*-\widehat R)$.

For a risk difference with positive asymptotic variance, the ratio of the
ideal bootstrap and sandwich standard errors thus converges to one. With a
fixed number $B$ of resamples, however, Monte Carlo variation in the
bootstrap standard error persists as the cohort grows. Its relative
standard deviation is approximately $(2B)^{-1/2}$, or $5\%$ at $B=200$.

\section{The distribution induced by CCW weights and its causal interpretation}\label{sec:setup}
In this section we develop the probabilistic foundations of CCW analysis.
We build on the framework of \citet{meah2026}, extending it to accommodate
competing risks. Our main objective is to characterize the distribution
induced by CCW weighting and to establish conditions under which it
coincides with the counterfactual distribution under the treatment
strategy of interest.

Central to our approach are two measures, $\Prob^g$ and $P^g$, associated
with each strategy $g$. The former is obtained by a change of measure on
the underlying probability space, with the cumulative CCW weight as its
Radon--Nikodym derivative, and the latter is the distribution of the
observed record $O$ under this measure. We show that these measures are
probability measures if and only if a positivity condition
(Assumption~\ref{ass:support}) holds. We also characterize the part of
the intervention distribution recovered by weighting when positivity
fails.

Under positivity alone, we derive the transition probabilities of the
observed process under $\Prob^g$ and obtain representations of the
corresponding risks in terms of both the g-formula and weighted hazards.
These results provide the statistical foundation for the estimation and
inference developed in Sections~\ref{sec:estimation} and~\ref{sec:theory}.

Finally, under the additional assumptions of consistency and sequential
exchangeability (Assumption~\ref{ass:causal}), we establish that
\begin{equation*}
    \underbrace{\vphantom{(}\Prob^g\circ O^{-1}}_{\mathclap{\text{distribution under weighting}\qquad}}
    =
    P^g
    =
    \underbrace{\Prob\circ(O^g)^{-1}}_{\mathclap{\qquad\text{counterfactual distribution}}},
\end{equation*}
where $O^g$ denotes the counterfactual record under strategy $g$ with
censoring prevented. This equality gives the weighted distribution its
causal interpretation.

The main results of this section are collected in
Theorem~\ref{thm:identification} and the subsequent corollary.

\subsection{Observed data and ordering}\label{sec:data}
All random variables are defined on a probability space $(\Omega,\mathcal F,\Prob)$ with
expectation $\E$, including the potential variables and the randomization of the
strategies introduced in Section~\ref{sec:causal}. The record $O$ of an individual takes
values in a measurable space $\mathcal O$ of records and has law
$P=\Prob\circ O^{-1}$ on $\mathcal O$, the \emph{observed-data law}.
Follow-up is divided into $K$ intervals indexed by $k=0,\ldots,K-1$. At the start of
interval $k$, $L_k$ denotes the measured covariates, with values in a Euclidean space, and $A_k\in\{0,1\}$ the treatment
decision. Follow-up can end with an event, whose type lies in a finite set $\mathcal Y$
containing the event of interest, labeled $1$, or with censoring. The event state $Y_k$
equals $0$ if no event has occurred by time $k$ and the type of the event otherwise, with
$Y_0=0$; with a single type, $\mathcal Y=\{1\}$ and $Y_k$ is the usual event indicator.
The indicator $C_k$ records censoring before the outcome at time $k$ is ascertained,
with $C_0=0$. Censoring comprises the exits that the
interventions below eliminate, so what counts as censoring depends on the estimand, in
line with the definition of \citet{young2020}. A competing event counts as censoring for a controlled direct effect and as a separate event type for a total effect (Example~\ref{ex:competing}). Loss to follow-up counts as censoring for
every estimand considered here. The
artificial censoring of clones (Section~\ref{sec:identification}) is not part of $C_k$. With a single event type and
loss to follow-up as the only censoring process, we recover the setting of
\citet{meah2026}.

Define the \emph{at-risk (observation) indicator} and the \emph{(available) history} by
\begin{equation*}
 \rho_k=\Ind\{C_k=0,Y_k=0\},\qquad
 H_k=(\overline L_k,\overline A_{k-1}),\qquad\text{with}\qquad \overline A_{-1}=\varnothing,
\end{equation*}
where overbars denote histories, such as $\overline L_k=(L_0,\ldots,L_k)$. On $\{\rho_k=1\}$
the variables of interval $k$ occur in the order
\begin{equation}\label{eq:ordering}
 L_k\ \longrightarrow\ A_k\ \longrightarrow\ C_{k+1}
 \ \longrightarrow\ (Y_{k+1},L_{k+1}).
\end{equation}
We observe $(Y_{k+1},L_{k+1})$ only if $C_{k+1}=0$. Censoring within an interval thus precedes ascertainment of that interval's outcome.
Denote by $\overline O_k$ the record through time~$k$, which consists of~$L_0$ and $(A_{j-1},C_j,Y_j,L_j)$ for $1\le j\le k$. Then $O=\overline O_K$ and $\overline O_k$ contains the same information as $H_k$ on $\{\rho_k=1\}$.

We employ the following \emph{stopping conventions}: at the first event or censoring we freeze the event and censoring indicators; they keep their values for the remaining intervals. All unused fields,
including the covariates $L_K$ at the end of follow-up, take fixed dummy
values. This gives every record the same length and makes its continuation
after stopping deterministic.

On observed, event-free histories, define
\begin{align}
 p_k(a\mid h)&=\Prob(A_k=a\mid H_k=h,\rho_k=1),\label{eq:p}\\
 c_k(h,a)&=\Prob(C_{k+1}=0\mid H_k=h,A_k=a,\rho_k=1),\label{eq:kappa}\\
 F_k(dy,dl\mid h,a)
   &=\Prob\bigl((Y_{k+1},L_{k+1})\in(dy,dl)
       \mid H_k=h,A_k=a,\rho_k=1,C_{k+1}=0\bigr).\label{eq:F}
\end{align}
Together with the stopping conventions, the law of $L_0$ and these kernels determine the observed-data law~$P$. If several censoring processes act in sequence, $c_k$ is the
product of the conditional probabilities of avoiding each process given
that all earlier ones were avoided. For example, loss may precede a
competing event within the interval. When the type of censoring is observed, we include it in the record.

Throughout, we use superscripts for strategies and subscripts for
times, event types and individuals, except in matrix entries such as
$V_{01}$.

\subsection{Admissible actions and treatment kernels}\label{sec:strategies}
Following \citet{meah2026}, a \emph{strategy} $g\in\{0,1\}$ is specified by admissible sets and a treatment
kernel supported on them. For each $k$ and each
history $h$, the set of \emph{admissible treatment decisions} is a non-empty set
$\mathcal A_k^g(h)\subseteq\{0,1\}$, measurable in $h$.  The \emph{adherence
probability}, that is, the observed probability of following the strategy~$g$
at decision~$k$ with this history, is
\begin{equation}\label{eq:pi}
 \pi_k^g(h)=\Prob\bigl(A_k\in\mathcal A_k^g(h)\mid H_k=h,\rho_k=1\bigr)=\sum_{a\in\mathcal A_k^g(h)}p_k(a\mid h).
\end{equation}
We call the decision \emph{free} if both actions are admissible, i.e.\ if $\mathcal A_k^g(h)=\{0,1\}$, in which case $\pi_k^g(h)=1$, and
\emph{binding} if the strategy requires a specific action, i.e.\ if~$\mathcal A_k^g(h)$ is a singleton. 

The second object needed to define a strategy is a \emph{treatment kernel}.
Throughout the main analysis we restrict the observed conditional law to
the admissible actions and renormalize it,
\begin{equation}\label{eq:q}
 q_k^g(a\mid h;P)=
   \frac{\Ind\{a\in\mathcal A_k^g(h)\}\,p_k(a\mid h)}{\pi_k^g(h)}.
\end{equation}
At a free decision $q_k^g=p_k$. At a binding decision $q_k^g$
assigns probability one to the required action. Where $\pi_k^g(h)=0$,
we complete the definition by placing unit mass on the smallest admissible
action. The choice will be immaterial under Assumption~\ref{ass:support}. The kernel
depends on the observed-data law $P$ through $p_k$; we
write $q^g=(q_k^g)_{k=0}^{K-1}$ and omit the argument~$P$ when it is fixed. This is the natural
intervention of \citet{meah2026}, and its kernel is the one implicitly targeted by the
standard CCW weight \citep{websterclark2024,meah2026}. We call a strategy with this kernel
an \emph{observed-law restricted strategy} rather than a natural one, because ``natural''
also refers to the natural value of treatment (Remark~\ref{rem:natural}).

Alternatively, an investigator could specify a pre-defined kernel $q(a\mid h)$ with a randomization distribution
at each free decision as the treatment kernel. The same admissible sets would then
describe a different strategy whenever that distribution differs from
$p_k$.

\begin{example}[Initiate by a deadline and continue]\label{ex:grace}
Fix $m\in\{0,\ldots,K\}$. Strategy $1$ requires initiation no later than decision
$m$ and continued treatment thereafter. Strategy $0$ never initiates. The decisions
$k<m$ form the \emph{grace period}, and $m$ is the \emph{deadline}.  On compatible,
event-free histories, set
\begin{equation*}
 \mathcal A_k^1(h)=
 \begin{cases}
 \{0,1\},&\overline a_{k-1}=\mathbf 0\text{ and }k<m,\\
 \{1\},&\text{otherwise},
 \end{cases}
 \qquad \mathcal A_k^0(h)=\{0\}.
\end{equation*}
An untreated individual follows the observed initiation probabilities
until decision $m$. If $m<K$, those still untreated and event-free at
$m$ must start then. Once treatment starts, it must continue. Thus $m=0$
requires immediate initiation and $m=K$ leaves initiation optional
throughout follow-up.

For $0<m<K$, the order in \eqref{eq:ordering} matters. An untreated individual with an
event recorded at time $m$ can contribute to both strategies, since the
event precedes decision $m$. An individual still untreated after decision
$m$ cannot contribute to strategy~$1$ in interval $m$, even if the event
occurs in that interval. Changing the grid can therefore change the
strategy. The rules may be defined arbitrarily at histories that are
already incompatible, because the corresponding weights are zero.
\end{example}

\begin{example}[Initiate after a threshold is crossed]\label{ex:dynamic}
In a \emph{dynamic} strategy the window opens when a covariate crosses a threshold
\citep{cain2010}. Let $U(h)$ be the first $j\le k$ at which a marker in $L_j$, such as
the CD4 cell count, has crossed the threshold, with $U(h)=\infty$ if it has not.
For a window of length $m$, strategy~$1$ requires initiation by
$U(h)+m$ and continued treatment thereafter. Set
\begin{equation*}
 \mathcal A_k^1(h)=
 \begin{cases}
 \{0\},&\overline a_{k-1}=\mathbf 0\text{ and }k<U(h),\\
 \{0,1\},&\overline a_{k-1}=\mathbf 0\text{ and }U(h)\le k<U(h)+m,\\
 \{1\},&\text{otherwise}.
 \end{cases}
\end{equation*}
An untreated individual must wait until the crossing, may initiate
at any decision from $U(h)$ to $U(h)+m-1$, and must initiate at $U(h)+m$
if still at risk and untreated and that decision falls within follow-up.
This rule excludes initiation before the crossing, as in \citet{cain2010}.
Example~5 of \citet{meah2026} allows it. During the window, \eqref{eq:q}
retains the observed initiation probabilities. As \citet{cain2010} point
out, assigning initiation times uniformly would define another strategy.
\end{example}

\begin{remark}[More strategies and treatment values]\label{rem:several}
The restriction to two strategies is for notation only: any finite set of strategies,
each with its own admissible sets, can be compared, such as several thresholds in
Example~\ref{ex:dynamic} or several grace periods $m$ in Example~\ref{ex:grace}. With
more than two treatment values, as when two active drugs are compared, a decision can be
neither free nor binding: when several but not all values are admissible, the kernel
\eqref{eq:q} keeps the observed law restricted to them.
Remark~\ref{rem:several-inference} returns to both extensions.
\end{remark}

\subsection{Causal estimands and assumptions}\label{sec:causal}
\paragraph{Potential trajectories.} Fix a treatment sequence
$\overline a=(a_0,\ldots,a_{K-1})$. Let $Y_j^{\overline a}$ and $L_j^{\overline a}$ be
the event state and covariates at time $j$ if treatment followed $\overline a$
and the censoring events specified in Section~\ref{sec:data} were prevented.
Indexing these variables only by the individual's own treatment presumes no
interference between individuals. They depend on $\overline a$ only through $\overline a_{j-1}$, obey
the stopping conventions and satisfy $Y_0^{\overline a}=0$ and $L_0^{\overline a}=L_0$.
Write
\begin{equation*}
    \mathcal Z_{k+1}^{\overline a}=(Y_j^{\overline a},L_j^{\overline a})_{j=k+1}^{K}
\end{equation*}
for the future trajectory.

\paragraph{Assigning a strategy.} Starting from $L_0$, generate a treatment
history recursively. While event-free, draw $A_k^g$ from
$q_k^g(\cdot\mid H_k^g;P)$ at the history
$H_k^g=(\overline L_k^{\overline A^g},\overline A_{k-1}^g)$ generated so far. Given $H_k^g$, use fresh
randomization independent of the potential variables and all previous
randomizations. This defines $\overline A^g=(A_0^g,\ldots,A_{K-1}^g)$, with
unused entries fixed to dummy values after an event. Set
\begin{equation*}
    Y_j^g=Y_j^{\overline A^g},\qquad L_j^g=L_j^{\overline A^g},\qquad\text{and}\qquad O^g=\bigl(L_0,(A_{j-1}^g,0,Y_j^g,L_j^g)_{j=1}^K\bigr).
\end{equation*}
Here $O^g$ is the \emph{counterfactual record} under strategy~$g$. We prevent censoring, rather than let outcomes continue unobserved after it
as in \citet{meah2026}, because a competing event counted as censoring leaves
no later outcome to observe (Example~\ref{ex:competing}).

\paragraph{Causal estimands.} The cumulative incidence of the event of interest by time $k$
under strategy $g$ with censoring prevented is $\Prob(Y_k^g=1)$.
With competing events it is not the complement of an overall survival probability. The causal
estimands are the risks $\Prob(Y_K^g=1)$ at the end of follow-up and their contrasts, the
causal risk difference and risk ratio
\begin{equation*}
 \Prob(Y_K^1=1)-\Prob(Y_K^0=1)\qquad\text{and}\qquad
 \Prob(Y_K^1=1)/\Prob(Y_K^0=1)\quad\bigl(\text{when $\Prob(Y_K^0=1)>0$}\bigr).
\end{equation*}
Under the assumptions below, Section~\ref{sec:identification} identifies them with
functionals of the observed-data law, the risks $R^g(P)$ and the
contrasts $\mathrm{RD}$ and $\mathrm{RR}$.

\paragraph{Assumptions.} We first specify which transitions must be possible
under the observed-data law for weighting to recover the intervention law.

\begin{assumption}[Support/Positivity]\label{ass:support}
For each strategy $g$ and decision time $k$, consider the event that $\rho_k=1$ and the
observed history is compatible with $g$ through decision $k-1$, that is,
$A_j\in\mathcal A_j^g(H_j)$ for $j<k$. On this event, assume that, almost surely,
$\pi_k^g(H_k)>0$ and $c_k(H_k,a)>0$ for every $a\in\mathcal A_k^g(H_k)$ with
$p_k(a\mid H_k)>0$.
\end{assumption}

Its first part says that every history compatible with~$g$ has a positive probability of
continuing to follow~$g$ at the next decision, and its second that such a continuation
has a positive probability of remaining uncensored. Support guarantees that the
likelihood ratios of Section~\ref{sec:identification} exist, but not that their variances
are finite. In measure-theoretic terms, it is the condition under which the law of the
record generated by the g-formula, with the treatment kernels $q_k^g$ and no censoring, is
absolutely continuous with respect to $P$; this law is then the law of the record under the
measure $\Prob^g$ of Section~\ref{sec:identification}, which has density $W_{K-1}^g$ with
respect to $\Prob$ (Theorem~\ref{thm:identification}(b)).

The next assumption connects potential and observed trajectories.
\begin{assumption}[Consistency and sequential exchangeability]\label{ass:causal}
For every fixed treatment sequence $\overline a$, if
$\overline A_{k-1}=\overline a_{k-1}$ and $C_1=\cdots=C_k=0$, then
$(Y_j,L_j)=(Y_j^{\overline a},L_j^{\overline a})$ for all $j\le k$.
For each such sequence, on histories with
$\overline A_{k-1}=\overline a_{k-1}$, there is no unmeasured confounding,
\begin{equation*}
 A_k\indep\mathcal Z_{k+1}^{\overline a}\mid H_k,\rho_k=1 ,
\end{equation*}
and, on histories that additionally have $A_k=a_k$, censoring is independent,
\begin{equation*}
 C_{k+1}\indep\mathcal Z_{k+1}^{\overline a}\mid H_k,A_k,\rho_k=1 .
\end{equation*}
\end{assumption}

Both conditions are required for every continuation $\overline a$, but each involves the
potential variables of that one sequence only. They form a strong version of sequential
exchangeability (\citealp{robins1986}; \citealp[Section~19.4]{hernanrobins2020}), since they concern the
whole future trajectory and not only the outcome. They are simple sufficient conditions
for the transitions of the counterfactual record $O^g$, in which censoring is eliminated,
to follow the kernels $F_k$ observed among the uncensored, so that $O^g$ has the
intervention law of Section~\ref{sec:identification} (Theorem~\ref{thm:identification}(c)); they
are not the weakest conditions under which $R^g$ is identified. With a single event type
they correspond to Assumptions~A1--A3 of \citet{meah2026}.

\subsection{Weights, change of measure, and identification}\label{sec:identification}
Each individual is given one clone per strategy. A clone is removed immediately before
the outcome interval in which its observed decision becomes incompatible with its
strategy. Write
\begin{equation}\label{eq:chi}
    \chi_k^g=\Ind\{A_k\in\mathcal A_k^g(H_k)\}
\end{equation}
for the \emph{compatibility indicator} of the current decision. It is a function of the
observed history and involves no estimated parameter.

\begin{figure}[t]
\centering
\begin{tikzpicture}[x=1.1cm,y=0.54cm,
  every node/.style={font=\small},
  free/.style={line width=3.4pt,draw=black!25,shorten <=0.7pt,shorten >=0.7pt},
  bind/.style={line width=3.4pt,draw=black!80,shorten <=0.7pt,shorten >=0.7pt},
  lost/.style={densely dotted,thick},
  cens/.style={cross out,draw=black,very thick,minimum size=6.5pt,inner sep=0pt},
  ev/.style={circle,fill=black,inner sep=0pt,minimum size=6.5pt},
  loss/.style={rectangle,draw=black,fill=white,thick,inner sep=0pt,minimum size=6pt}]
\def\off{5.6}
\foreach \tk in {0,...,4} {
  \draw[black!12] (\tk,-0.6) -- (\tk,4.6);
  \draw[black!12] (\off+\tk,-0.6) -- (\off+\tk,4.6);
  \node[below] at (\tk,-0.6) {$\tk$};
  \node[below] at (\off+\tk,-0.6) {$\tk$};
}
\node at (2,-1.65) {time};
\node at (\off+2,-1.65) {time};
\draw[dashed,thick] (2,-0.6) -- (2,4.7) node[above,inner sep=1pt] {$m$};
\node[font=\small\bfseries] at (2,5.7) {Strategy 1: initiate by $m$, continue};
\node[font=\small\bfseries] at (\off+2,5.7) {Strategy 0: never initiate};
\node[anchor=east] at (-0.3,4.75) {observed $A_k$};
\foreach \yy/\lab/\seq in {4/a/{0\,1\,1\,0},3/b/{0\,0\,1\,1},2/c/{0\,0\,0\,0},1/d/{0\,0\,\phantom{0\,0}},0/e/{0\,0\,\phantom{0\,0}}} {
  \node[anchor=west] at (-2.3,\yy) {(\lab)};
  \node[anchor=east] at (-0.3,\yy) {$\seq$};
}
\foreach \kk in {0,1} \draw[free] (\kk,4) -- (\kk+1,4);
\draw[bind] (2,4) -- (3,4);
\node[cens] at (3,4) {};
\draw[bind] (\off,4) -- (\off+1,4);
\node[cens] at (\off+1,4) {};
\foreach \kk in {0,1} \draw[free] (\kk,3) -- (\kk+1,3);
\foreach \kk in {2,3} \draw[bind] (\kk,3) -- (\kk+1,3);
\foreach \kk in {0,1} \draw[bind] (\off+\kk,3) -- (\off+\kk+1,3);
\node[cens] at (\off+2,3) {};
\foreach \kk in {0,1} \draw[free] (\kk,2) -- (\kk+1,2);
\node[cens] at (2,2) {};
\foreach \kk in {0,...,3} \draw[bind] (\off+\kk,2) -- (\off+\kk+1,2);
\foreach \kk in {0,1} \draw[free] (\kk,1) -- (\kk+1,1);
\node[ev] at (2,1) {};
\foreach \kk in {0,1} \draw[bind] (\off+\kk,1) -- (\off+\kk+1,1);
\node[ev] at (\off+2,1) {};
\draw[free] (0,0) -- (1,0);
\draw[lost] (1,0) -- (1.5,0);
\node[loss] at (1.5,0) {};
\draw[bind] (\off,0) -- (\off+1,0);
\draw[lost] (\off+1,0) -- (\off+1.5,0);
\node[loss] at (\off+1.5,0) {};
\draw[free,shorten <=0pt,shorten >=0pt] (-0.9,-2.8) -- (-0.3,-2.8);
\node[anchor=west] at (-0.2,-2.8) {free decision, $\chi_k^g/\pi_k^g=1$};
\draw[bind,shorten <=0pt,shorten >=0pt] (4.4,-2.8) -- (5.0,-2.8);
\node[anchor=west] at (5.1,-2.8) {binding decision, factor $1/\pi_k^g$};
\node[cens] at (-0.6,-3.6) {};
\node[anchor=west] at (-0.2,-3.6) {artificial censoring};
\node[ev] at (4.7,-3.6) {};
\node[anchor=west] at (5.1,-3.6) {event};
\node[loss] at (6.6,-3.6) {};
\node[anchor=west] at (6.9,-3.6) {censoring};
\end{tikzpicture}
\caption{Clones of five patients under the strategies of Example~\ref{ex:grace} with
$K=4$ and $m=2$. The digits show treatment decisions. Patient (a) starts at
decision~$1$ and stops at decision~$3$, (b) starts at the deadline, and
(c) never starts. Patient (d) has the event at time~$2$ and (e) is censored
during interval~$1$. Solid segments indicate positive risk-set weights.
The treatment factor is one on light segments and $1/\pi_k^g(H_k)$ on
dark segments. Both include $1/c_k(H_k,A_k)$. Dotted segments mark the interval of censoring, where the risk-set
weight is zero.}
\label{fig:clones}
\end{figure}
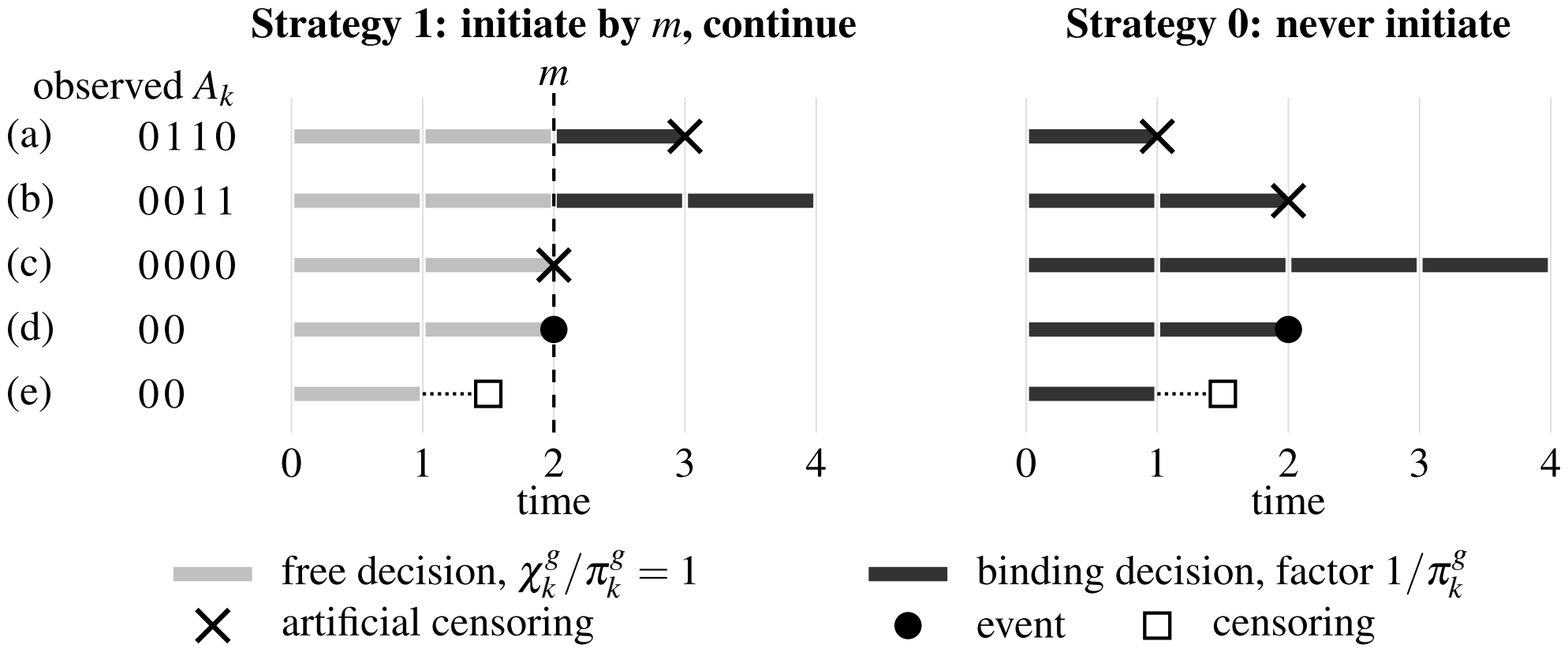

The \emph{combined adherence and censoring weight} is defined recursively. Set $W_{-1}^g=1$. On $\{\rho_k=0\}$ no decision remains and we set
$W_k^g=W_{k-1}^g$, so the weight accumulated at an event is retained. On $\{\rho_k=1\}$,
\begin{equation}\label{eq:Q}
    W_k^g=W_{k-1}^g\,\frac{\chi_k^g}{\pi_k^g(H_k)}\,\frac{\Ind\{C_{k+1}=0\}}{c_k(H_k,A_k)}.
\end{equation}
Under Assumption~\ref{ass:causal}, the first factor corrects for the selection made by artificial censoring, and the second corrects for selection due to the censoring events specified for the estimand. We set a ratio with zero denominator to zero. Since each denominator is the conditional probability that its numerator equals one, a zero denominator almost surely comes with a zero numerator. A weight that has become zero, through artificial or other censoring, remains zero, and we never evaluate later factors after this. The process $(W_k^g)_{k=-1}^{K-1}$ is a non-negative supermartingale, and it is
a (true) martingale exactly under Assumption~\ref{ass:support} (Theorem~\ref{thm:identification}(a)).

Figure~\ref{fig:clones} illustrates the construction for Example~\ref{ex:grace} with
$K=4$ and $m=2$. Under
strategy~$1$, initiation inside the window contributes no treatment factor: the clone of patient (a) receives its first treatment factor at
decision~$2$, for continuing, and that of patient (b) at the deadline, for
initiating, where it stands in for clones that are artificially censored at the
deadline, such as
that of (c). Under strategy~$0$ every decision is binding, and each compatible decision
contributes the factor $1/p_k(0\mid H_k)$. An event of an untreated individual before the
deadline counts under both strategies, as for (d), and loss to follow-up ends every
remaining clone in the same interval, as for (e).

\paragraph{The change of measure.} Let $\Prob^g$ be the measure on $\mathcal F$ with density
$W_{K-1}^g$ with respect to $\Prob$, and let $P^g$ be the image measure of $\Prob^g$ 
under~$O$; that is,
\begin{equation*}
    \Prob^g(B)=\E[W_{K-1}^g\Ind_B]\qquad\text{for $B\in\mathcal F$},
    \qquad\text{and}\qquad P^g=\Prob^g\circ O^{-1}.
\end{equation*}
By Theorem~\ref{thm:identification}(a) below, $\Prob^g$, and thus~$P^g$, is a
probability measure under Assumption~\ref{ass:support}. Write $\E^g$ for expectation under
$\Prob^g$ in this case. The
variables $A_k$, $C_k$, $Y_k$, $L_k$, $H_k$, and $\overline O_k$ are the same under $\Prob$ and
$\Prob^g$; only their joint law changes, one transition at a time. At decision $k$, the
treatment factor of \eqref{eq:Q} multiplies the observed probability $p_k(a\mid H_k)$ of
each treatment value $a$ by $\Ind\{a\in\mathcal A_k^g(H_k)\}/\pi_k^g(H_k)$, which turns
it into $q_k^g(a\mid H_k;P)$, and the censoring factor divides the probability $c_k$ of
remaining uncensored by itself, which removes censoring; the law of $L_0$ and the kernels
$F_k$ stay as observed (Theorem~\ref{thm:identification}(b)).

The above description concerns the restriction of $\Prob^g$ to the $\sigma$-algebra
$\sigma(O)$ generated by the record. The density can also change the law of
variables outside the record; for example, if an unmeasured baseline variable
predicts treatment, weighting generally changes its distribution, whereas
intervening on treatment would not. The same applies to the potential variables.
Thus $\Prob^g$ should not be interpreted as the law on $\mathcal F$ of a world in
which strategy $g$ is imposed; the causal statement in
Theorem~\ref{thm:identification}(c) concerns only the law of the record.

The law $P^g$ of the record under $\Prob^g$ is the \emph{intervention law} of strategy $g$.
It is a functional of $P$; we have $\omega^g(O)=W_{K-1}^g$ for some measurable function
$\omega^g$ on $\mathcal O$ which $P$ determines up to null-sets,
so
\begin{equation}
\label{eq:omega}
    P^g(B)=\int_{\{O\in B\}}W_{K-1}^g\,d\Prob=\int_B\omega^g\,dP,
\end{equation}
that is, $dP^g/dP=\omega^g$ almost surely. In particular, $P^g$ depends on $\Prob$ only through~$P$
and not on the versions chosen for $p_k$ and $c_k$.

Finally, define the \emph{risk-set weights}
\begin{equation*}
    w_k^g=\rho_k W_k^g
\end{equation*}
for $0\le k\le K-1$. Almost surely, $w_k^g$ is positive exactly when the individual is event-free at
time~$k$, has followed $g$ through decision~$k$, and is uncensored through
time~$k+1$. The weighted hazards in \eqref{eq:hazard-id}, and hence the product
representation \eqref{eq:lambda-def} of the risk, depend on the weights only
through $w_k^g$.

\begin{theorem}[Change of measure and identification]\label{thm:identification}
Fix a strategy $g$.
\begin{enumerate}[label=(\alph*)]
\item \emph{Change of measure.}
The weight process $(W_k^g)_{k=-1}^{K-1}$ is a non-negative supermartingale
with $W_{-1}^g=1$ relative to the filtration
$\mathcal F_k^O=\sigma(\overline O_{k+1})$. The following are equivalent:
\begin{enumerate}[label=(\roman*),leftmargin=2.2em,itemsep=0pt]
\item Assumption~\ref{ass:support} holds for $g$,
\item $(W_k^g)_{k=-1}^{K-1}$ is a martingale,
\item $\E[W_{K-1}^g]=1$,
\item $\Prob^g$ is a probability measure.
\end{enumerate}
Under these equivalent conditions,
\begin{equation}\label{eq:change-measure}
 \E\bigl[W_k^g f\bigr]=\E^g[f]
\end{equation}
for $k=-1,\ldots,K-1$ and every bounded measurable function $f$ of $\overline O_{k+1}$. In
particular, for $0\le k<K$,
\begin{align}
 \E[w_k^g]&=\Prob^g(Y_k=0),\qquad\text{and}\notag\\
 \Prob^g(Y_{k+1}=y\mid Y_k=0)&=\frac{\E[w^g_k\Ind\{Y_{k+1}=y\}]}{\E[w^g_k]}
 \qquad\text{if $\Prob^g(Y_k=0)>0$}.
 \label{eq:hazard-id}
\end{align}
\item \emph{g-formula.} If Assumption~\ref{ass:support} holds,
then under $\Prob^g$, $L_0$ has its observed law, $C_K=0$ almost
surely, and for $k=0,\ldots,K-1$ on $\{Y_k=0\}$,
\begin{equation*}
 A_k\mid\overline O_k\sim q_k^g(\cdot\mid H_k;P)\qquad\text{and}\qquad
 (Y_{k+1},L_{k+1})\mid\overline O_k,A_k\sim F_k(\cdot\mid H_k,A_k).
\end{equation*}
\item \emph{Identification.} If Assumptions~\ref{ass:support} and~\ref{ass:causal} hold,
then $\Prob\circ(O^g)^{-1}=P^g$. In particular,
\begin{equation*}
 \Prob(Y_k^g=1)=\Prob^g(Y_k=1)\qquad\text{and}\qquad
 \Prob(Y_{k+1}^g=y\mid Y_k^g=0)=\Prob^g(Y_{k+1}=y\mid Y_k=0),
\end{equation*}
the latter whenever $\Prob^g(Y_k=0)>0$.
\end{enumerate}
\end{theorem}

\paragraph{Risks and hazards.} By Theorem~\ref{thm:identification}(c), the causal
risks $\Prob(Y_k^g=1)$ of Section~\ref{sec:causal} equal $\Prob^g(Y_k=1)$ when
Assumptions~\ref{ass:support} and~\ref{ass:causal} hold. The latter
probabilities are determined by the observed-data law $P$, and they are the
parameters we estimate. For $k=0,\ldots,K$, define
\begin{equation}\label{eq:estimands}
 r^g(k)=\Prob^g(Y_k=1)\qquad\text{and}\qquad R^g=r^g(K),
\end{equation}
and the contrasts $\mathrm{RD}=R^1-R^0$ and $\mathrm{RR}=R^1/R^0$ ($R^0>0$),
the statistical counterparts of the causal risk difference and risk ratio. The discrete
type-specific hazards under the two strategies and the product representation of the
risk are
\begin{equation}\label{eq:lambda-def}
 \lambda^g_{ky}=\Prob^g(Y_{k+1}=y\mid Y_k=0)\qquad\text{and}\qquad
 R^g=\sum_{k=0}^{K-1}\lambda^g_{k1}\prod_{j<k}(1-\lambda^g_{j\cdot}),
\end{equation}
where $y\in\mathcal Y$ and $\lambda^g_{j\cdot}=\sum_{y\in\mathcal Y}\lambda^g_{jy}$ is the
hazard of any event, whenever the relevant event-free probabilities are positive. With a
single type we drop the index $y$, and $R^g=1-\prod_{k=0}^{K-1}(1-\lambda^g_k)$.
By the definition of~$\Prob^g$, $R^g=\E[W_{K-1}^g\Ind\{Y_K=1\}]$, and by Theorem~\ref{thm:identification}(a),
$\lambda^g_{ky}$ is the ratio \eqref{eq:hazard-id} of weighted means over the risk~set.
Hence, the weights together with the observed record determine the risk and hazards.

\paragraph{What does support guarantee?} Parts (a) and (b) involve only the
observed record and its law $P$. No potential variable appears in them, and
they require Assumption~\ref{ass:support} but no causal assumption. In
particular, each risk $r^g(k)$ is determined by $P$ and can be estimated
from the data whether or not the causal assumptions hold. The estimators and
statistical results of Sections~\ref{sec:estimation} and~\ref{sec:theory}
rest on these two parts alone. Part (a) expresses the hazards as ratios of
weighted means, with all event types sharing the risk-set weight~$w_k^g$.
Part (b) shows that $P^g$ is the law of a record generated one interval at a
time by the kernels $q_k^g$ and $F_k$, with censoring removed. This is the
g-formula of \citet{robins1986} for the intervention $q^g$. Without support
the weighted law and the g-formula law separate, and the following corollary
says by how much.

\begin{corollary}[What the weights recover without support]
Let $\widetilde P^g$ denote the probability law generated by the transitions in
part (b) from the observed baseline law, for any fixed versions of the
kernels. With or without Assumption~\ref{ass:support}, the absolutely
continuous part of $\widetilde P^g$ relative to $P$ is $P^g$, with density
$\omega^g$ (see~\eqref{eq:omega}). The singular part has mass
$1-\E[W_{K-1}^g]$. By part (a), this mass is zero if and only if
Assumption~\ref{ass:support} holds for~$g$. Moreover, for $0\le k\le K$,
\begin{equation*}
    r^g(k)\le\widetilde P^g(Y_k=1)\le r^g(k)+1-\E[W_{k-1}^g].
\end{equation*}
\end{corollary}
Without support, the weighted risk $r^g(k)$ is thus only a lower bound for
the g-formula risk, which can then depend on kernel values that the data do
not determine. The width of the bounds depends only on support up to
time $k$, so a later failure leaves earlier risks unaffected. In the rest of
the article we assume support.

Support does not make the weights well behaved. Near violations give
heavy-tailed weights, and the variance results of Section~\ref{sec:theory}
need their second moments (Assumption~\ref{ass:regular}). Since
$\E[W_k^g]=1$ for every $k$ under Assumption~\ref{ass:support}, the mean of
the fitted weights at each time is a diagnostic. Take it over all $n$
individuals, retaining weights after events and including zeros after
censoring. A mean far from one can reflect poor support, sampling variability
or a misspecified weight model \citep{cole2008,austin2015}.

\paragraph{What does causal identification add?} Under
Assumption~\ref{ass:causal}, part (c) makes $P^g$ the law of the
counterfactual record $O^g$. Then $r^g(k)$ is the cumulative incidence
$\Prob(Y_k^g=1)$ under strategy~$g$, and $\mathrm{RD}$ and $\mathrm{RR}$ are
the causal contrasts of Section~\ref{sec:causal}. This is the equality
$\Prob\circ(O^g)^{-1}=P^g$ displayed at the start of the section. It replaces
the observed variables by counterfactual ones and is causal, whereas
$P^g=\Prob^g\circ O^{-1}$ changes the measure and concerns the observed
record alone. Other conditions give the same functional another causal
meaning (Remark~\ref{rem:natural}). Whatever the interpretation, the
statistical target is $R^g=R^g(P)$, and the analysis of
Sections~\ref{sec:estimation} and~\ref{sec:theory} remains meaningful even when the
causal assumptions are in doubt.

With a single event type and loss to follow-up as the only censoring process,
taking $f=\Ind\{Y_k=0\}$ and $f=\Ind\{Y_k=0,Y_{k+1}=1\}$ in
\eqref{eq:change-measure} and using part (c) gives Lemma~9 of
\citet{meah2026} for the kernel $q=q^g$. Our theorem also covers several
event types and censoring processes.

\begin{example}[Competing events]\label{ex:competing}
Suppose that death from another cause can preclude the event of
interest. The choice of estimand determines how to record this death
\citep{young2020}.

\emph{Total effect.} Record the competing event as type~$2$ and let
$\mathcal Y=\{1,2\}$. The intervention prevents loss to follow-up but
allows the competing event to occur. Under part (c), $R^1-R^0$ is the
total effect on cumulative incidence, including any effect through
the competing event. Reporting $\Prob^g(Y_K=2)$ alongside $R^g$ can
help interpret the contrast.

\emph{Controlled direct effect.} Count the competing event as censoring
after loss to follow-up within each interval. Now $\mathcal Y=\{1\}$
and the intervention prevents both exits. Under part (c), $R^1-R^0$
is the controlled direct effect under elimination of the competing event.
Here $c_k$ is the probability of avoiding both exits. When their order
is recorded, the two conditional probabilities can be modeled separately.

The support and exchangeability conditions  differ for the two analyses.
For the total effect, the censoring condition
of Assumption~\ref{ass:causal} concerns loss to follow-up alone. The
competing event is part of the potential trajectory, so nothing is assumed
about why it occurs. For the controlled direct effect, support requires a
positive probability of avoiding the competing event on every compatible
history, and the censoring condition requires that its occurrence be
independent of the future trajectory given the measured history. This fails if an unmeasured factor affects both the competing event and the
event of interest.
Neither censoring condition implies the other. With a grace period, the direct effect also
applies initiation probabilities observed among patients still free of the
competing event to patients who would otherwise have experienced it.

In either analysis the hazards are building blocks of the risk. Their
contrasts need not have a causal interpretation \citep{young2020}.
\end{example}

\begin{remark}[Natural values]\label{rem:natural}
Our strategy randomizes at free decisions; each patient in effect tosses a
coin that prescribes treatment with probability $q_k^g(1\mid H_k^g;P)$, and
the toss is independent of everything else about the patient given the
history. A \emph{natural-value} strategy \citep{young2014,wanis2024} is a
different intervention: at a free decision it leaves the choice to the
patient, who takes the action they would have chosen themselves given the
interventions so far. Formally, this action is a potential variable
$A_k^{\overline a}$, the natural value of treatment at decision $k$ when earlier
treatment has been set to $\overline a_{k-1}$ and censoring prevented. At binding
decisions the two strategies prescribe the same action.

The two strategies can treat equally often at every history and still give
different risks. A patient's own choice may be associated with their
prognosis in ways the measured history does not capture, which the coin
toss cannot. The natural-value risk is nevertheless identified by the same functional
$R^g(P)$, under different assumptions. Treatment exchangeability at free
decisions is no longer needed, since the strategy does not interfere with
the choice there. It is replaced by consistency for treatment, which states
that the observed action at a free decision is the natural value. The
exchangeability conditions at binding decisions and for censoring must then
also cover the later natural values. Neither set of assumptions implies the
other.
\end{remark}

\section{Estimating strategy-specific hazards and risks}\label{sec:estimation}
Our aim is to estimate the cumulative incidence $R^g$ of the event of
interest by time $K$ and by extension the discrete type-specific hazards
$\lambda^g_{ky}$ in \eqref{eq:lambda-def}. With a single event type we
write $\lambda_k^g$. We assume support (Assumption~\ref{ass:support}) and
positive event-free probabilities: $\Prob^g(Y_k=0)>0$ for
$k=0,\ldots,K-1$. The latter ensures that the hazards are well defined.

By Theorem~\ref{thm:identification}(a), see~\eqref{eq:hazard-id}, each
hazard is a ratio of weighted means under the observed-data law~$P$, and by~\eqref{eq:Q} the only unknown components of the weights are the
adherence probabilities~$\pi_k^g$ and the censoring probabilities~$c_k$.
Estimating the hazards therefore reduces to estimating these two
quantities. This does not require Assumption~\ref{ass:causal}, but the
assumption gives the estimated hazards and risks their causal
interpretation through Theorem~\ref{thm:identification}(c).

In Section~\ref{sec:product-fit} we replace the expectations in
\eqref{eq:hazard-id} by sample averages and the unknown weights by
estimates. In Section~\ref{sec:weight-fit} we suggest two ways of
estimating the weights: combining a common censoring model with either a
treatment model or separate adherence models for the two strategies.

\subsection{From the weight models to the risks}\label{sec:product-fit}
Let $O_1,\ldots,O_n$ be independent copies of~$O$ with law~$P$.
Each individual contributes to both strategies via its clones.
With the time grid and admissible sets fixed, recall
that for an individual at risk with history~$h$, $\pi_k^g(h)$ is the
probability of taking an action admissible under~$g$ (the adherence
probability) and $c_k(h,a)$ is the probability of remaining uncensored
given action~$a$.

One approach is to fit models for $p_k(a\mid h)$ and
$c_k(h,a)$ (\eqref{eq:p} and \eqref{eq:kappa}, respectively). Summing the fitted treatment probabilities
over the admissible actions gives $\widehat\pi_k^g(h)$ by \eqref{eq:pi}.
Alternatively, we can retain the model for $c_k(h,a)$ and model
$\pi_k^g(h)$ directly at binding decisions.

In either approach, let $\gamma\in\Gamma\subseteq\R^p$ collect the
model parameters and write $W_k^g(O;\gamma)$ for the resulting
weight in \eqref{eq:Q}. The risk-set weight is
$w_k^g(O;\gamma)=\rho_k W_k^g(O;\gamma)$. For fixed $P$ and $0<\E[w_k^g(O;\gamma)]<\infty$, define
\begin{equation*}
    \lambda^g_{ky}(\gamma;P)=
    \frac{\E[w_k^g(O;\gamma)\Ind\{Y_{k+1}=y\}]}{\E[w_k^g(O;\gamma)]}.
\end{equation*}
Let $\widehat\gamma$ be an estimator of the weight model parameters with
probability limit $\gamma_0$ as $n\to\infty$. If the models recover the true risk-set weights,
that is, $w_k^g(O;\gamma_0)=w_k^g$ almost surely for all $g$ and $k$,
then \eqref{eq:hazard-id} implies
\begin{equation*}
    \lambda_{ky}^g(\gamma_0;P)=\lambda_{ky}^g.
\end{equation*}
Remark~\ref{rem:misspecified} considers misspecified weight models.

The plug-in estimator of each hazard replaces $\gamma_0$ by
$\widehat\gamma$ and both expectations by sample averages. We then
substitute the estimated hazards into \eqref{eq:lambda-def}.
Writing $\widehat w^g_{ik}=w_k^g(O_i;\widehat\gamma)$, we obtain
\begin{equation}\label{eq:estimator}
 \widehat\lambda^g_{ky}=\frac{\sum_{i=1}^n\widehat w^g_{ik}\Ind\{Y_{i,k+1}=y\}}
                       {\sum_{i=1}^n\widehat w^g_{ik}}\qquad\text{and}\qquad
 \widehat R^g=\sum_{k=0}^{K-1}\widehat\lambda^g_{k1}\prod_{j<k}(1-\widehat\lambda^g_{j\cdot}).
\end{equation}
Here $\widehat\lambda^g_{j\cdot}=\sum_{y\in\mathcal Y}\widehat\lambda^g_{jy}$.
The weighted product estimator $\widehat R^g$ in \eqref{eq:estimator} is
the discrete-time weighted Aalen--Johansen estimator of cumulative
incidence. It lies in $[0,1]$ whenever the denominators are positive.
With a single event type it reduces to one minus the weighted
Kaplan--Meier survival estimator,
\begin{equation*}
    \widehat R^g=1-\prod_{k=0}^{K-1}(1-\widehat\lambda_k^g).
\end{equation*}

We use the weights in \eqref{eq:Q} without stabilizing numerators and
normalize separately within each risk set. Multiplying all weights in a
risk set by the same positive factor therefore leaves \eqref{eq:estimator}
unchanged. Stabilization factors that vary within a risk set and
truncation of large weights can each change the probability limit of
$\widehat R^g$.

\subsection{Models for treatment, adherence and censoring}\label{sec:weight-fit}
To estimate $\pi_k^g$, we can fit a model for the treatment probability
$p_k$ in \eqref{eq:p} to the original records and obtain $\widehat\pi_k^g$
from \eqref{eq:pi} (Example~\ref{ex:original-fit}). Alternatively, we can
model the adherence probability $\pi_k^g$ directly for each strategy,
with the compatibility indicator $\chi_k^g$ in \eqref{eq:chi} as the
response among the clones of that strategy (Example~\ref{ex:clone-fit}).

Both approaches are used in applications, typically with pooled
logistic regression \citep{gaber2024,manzanilla2026}. For each model we fit a single
regression across intervals. Time indicators and interactions allow the
intercept and slopes to vary by interval.

In either case we seek a solution $\widehat\gamma$ to
\begin{equation}\label{eq:nuisance-root}
 \sum_{i=1}^n s(O_i;\widehat\gamma)=0,\qquad\text{where $s(O;\gamma)\in\R^p$}.
\end{equation}
The estimating function $s(O;\gamma)$ collects the contributions of
one individual across all decision times, strategies and models.
It may be a likelihood score, as in Example~\ref{ex:original-fit}, or it
may also stack the scores of separately fitted models, which need not
form the score of a joint likelihood, as in Example~\ref{ex:clone-fit}.

\begin{example}[Treatment and censoring models fitted to the original records]\label{ex:original-fit}
We fit one model for the treatment probability \eqref{eq:p} and one for
the probability \eqref{eq:kappa} of remaining uncensored. Both are fitted
to the original records, with one row per eligible individual and
interval. Each observation thus enters its model once, however many
clones remain.

We call a response \emph{structurally determined} if its value is known
before it is observed: $A_k$ from the history $H_k$, or $C_{k+1}$ from
$(H_k,A_k)$. Treatment is structurally determined, for
instance, when irreversible treatment has started or when a strict
contraindication recorded in the history prevents it. Censoring is structurally
determined when it cannot occur in interval $k$, for instance because
the data source rules out loss to follow-up in that interval. Censoring that
is structurally determined to occur would violate Assumption~\ref{ass:support},
so this is precluded.

An individual is \emph{eligible} for a model at time $k$ if it is still at risk,
$\rho_k=1$, and the corresponding response is not structurally determined. Let
$\mathcal T_A(O)$ and $\mathcal T_C(O)$ denote the sets of eligible
times for the treatment and the censoring model, respectively. At times when
the response is structurally determined and $\rho_k=1$, we use the known
probabilities $p_k(1\mid H_k)\in\{0,1\}$ and $c_k=1$.

For pre-specified covariate vectors $x_k=x_k(H_k)$ and
$z_k=z_k(H_k,A_k)$ we consider the pair of logistic models for
$(p_k,c_k)$:
\begin{equation}\label{eq:logistic-models}
    p_k(1\mid H_k;\gamma_A)=\expit(x_k^\top\gamma_A)\qquad\text{and}\qquad
    c_k(H_k,A_k;\gamma_C)=\expit(z_k^\top\gamma_C),
\end{equation}
and we put $\gamma=(\gamma_A^\top,\gamma_C^\top)^\top$. The scores are
\begin{align}
 s_A(O;\gamma_A)
   &=\sum_{k\in\mathcal T_A(O)} x_k\bigl(A_k-p_k(1\mid H_k;\gamma_A)\bigr),\label{eq:score-a}\\
 s_C(O;\gamma_C)
   &=\sum_{k\in\mathcal T_C(O)} z_k
        \bigl(\Ind\{C_{k+1}=0\}-c_k(H_k,A_k;\gamma_C)\bigr).\label{eq:score-c}
\end{align}
By \eqref{eq:ordering}, censoring is ascertained before the
outcome. For $k\in\mathcal T_C(O)$ the response $\Ind\{C_{k+1}=0\}$ in \eqref{eq:score-c}
is therefore zero if the individual is censored and one otherwise, including
when an event is observed in interval $k$.

For the semiparametric model with~\eqref{eq:logistic-models}, and the law of
$L_0$ and the kernels $F_k$ in \eqref{eq:F} left unrestricted, \eqref{eq:score-a}
and \eqref{eq:score-c} together give the likelihood score for~$\gamma$.

In \citet{cain2010}, a pooled logistic model for treatment initiation is fitted
to the original records (first half of~\eqref{eq:logistic-models}) to compare
strategies of the form ``initiate treatment within $m$ months after the
recorded CD4 cell count first drops below $x$ $\text{cells}/\text{mm}^3$'' in the French
Hospital Database on HIV. In \citet{lesko2016}, models of the
form~\eqref{eq:logistic-models} for treatment initiation and loss to
follow-up are fitted to compare immediate and deferred antiretroviral
therapy in a US clinical cohort. That analysis has no grace period and
involves no cloning.
\end{example}

\begin{example}[Adherence models fitted to the clone risk sets]\label{ex:clone-fit}
We keep the censoring model of Example~\ref{ex:original-fit} and replace
the treatment model by one model for the adherence probability~$\pi_k^g$
per strategy, fitted to the clones of that strategy.

For each strategy $g$, the \emph{clone risk set} at decision $k$ consists
of the clones still at risk and compatible with $g$ just before that
decision. Let
\begin{equation*}
    \overline\chi_{k-1}^g=\prod_{j<k}\chi_j^g\qquad\text{and}\qquad b_k^g=\Ind\{\lvert\mathcal A_k^g(H_k)\rvert=1\}
\end{equation*}
indicate compatibility with $g$ through decision $k-1$ and a binding decision,
respectively. Since $\pi_k^g=1$ at free decisions,
we fit the model only at binding decisions. A clone is thus
eligible for the regression at decision $k$ if
$k\in\mathcal T_A(O)$, $\overline\chi_{k-1}^g=1$ and $b_k^g=1$, that is, if
it belongs to the clone risk set and the decision is binding and not
structurally determined. The response is $\chi_k^g$.
Past compatibility is a function of $H_k$, so the conditional mean of
$\chi_k^g$ given $H_k$ among eligible clones is still $\pi_k^g(H_k)$.
For pre-specified covariate vectors
$x_k^g=x_k^g(H_k)$, let
\begin{equation}\label{eq:logistic-pi}
    \pi_k^g(H_k;\gamma_A^g)=\expit\bigl((x_k^g)^\top\gamma_A^g\bigr).
\end{equation}
The corresponding score is
\begin{equation}
    s^g_A(O;\gamma^g_A)=
    \sum_{k\in\mathcal T_A(O)}\overline\chi_{k-1}^g\,b_k^g\,x_k^g
    \bigl(\chi_k^g-\pi_k^g(H_k;\gamma^g_A)\bigr).
\end{equation}
For $k\in\mathcal T_A(O)$, the factor $\overline\chi_{k-1}^g b_k^g$
determines eligibility before $A_k$ is observed. An eligible clone
that deviates at $k$ contributes a zero response at $k$ (i.e.\ $\chi_k^g=0$)
and no later rows. For $\gamma=((\gamma_A^0)^\top,(\gamma_A^1)^\top,\gamma_C^\top)^\top$,
we stack $s_A^0$, $s_A^1$ and the common censoring score \eqref{eq:score-c}
to form $s$ in \eqref{eq:nuisance-root}.

This direct modeling of adherence follows \citet{meah2026}. In an
application, \citet{mcconeghy2024} compared COVID-19 vaccination within
seven days with no vaccination, following US veterans for 60 days.
They fitted a separate pooled logistic regression for each strategy,
analogous to \eqref{eq:logistic-pi}, to estimate the cumulative
probability of remaining uncensored.
\end{example}

\begin{example}[Fitting the weights during and after a grace period]\label{ex:grace-fit}
In Example~\ref{ex:grace}, let $0<m<K$ and consider a patient still
untreated and at risk just before decision $k\le m$. For
$k\in\mathcal T_A(O)$ write $\widehat p_k=p_k(1\mid H_k;\widehat\gamma_A)$
as fitted in Example~\ref{ex:original-fit}. Strategy~0 requires no
treatment, so $\widehat\pi_k^0=1-\widehat p_k$. Strategy~1 allows either action
before $m$ and requires initiation at $m$, so $\widehat\pi_k^1=1$ for $k<m$
and $\widehat\pi_m^1=\widehat p_m$.

Figure~\ref{fig:rows} follows the five patients in Figure~\ref{fig:clones}
($K=4$, $m=2$). Assume that treatment can be discontinued, all observed
decisions belong to $\mathcal T_A(O)$ and censoring is possible in every
interval. Patients (a)--(c) remain under observation and event-free throughout.

\begin{figure}[!ht]
\centering
\begin{tikzpicture}[x=0.52cm,y=0.51cm,
  every node/.style={font=\small,inner sep=0pt},
  heading/.style={font=\small\bfseries},
  subhead/.style={font=\footnotesize},
  absent/.style={text=black!55}]
\foreach \x/\titletext in {0/Original records,9.6/Adherence regressions,19.2/Weighted hazards}{
  \node[heading] at (\x+3.775,8.35) {\titletext};
  \draw[line width=.55pt] (\x-.47,7.88) -- (\x+8.02,7.88);
}
\foreach \x/\titletext/\response/\total in {
  0/Treatment/{A_k}/16,4.55/Uncensored/{\Ind\{C_{k+1}=0\}}/16,
  9.6/Strategy 1/{\chi_k^1}/5,14.15/Strategy 0/{\chi_k^0}/13,
  19.2/Strategy 1/{\Ind\{Y_{k+1}=1\}}/12,23.75/Strategy 0/{\Ind\{Y_{k+1}=1\}}/10}{
  \node[subhead] at (\x+1.5,7.3) {\titletext};
  \node[subhead] at (\x+1.5,6.47) {$\response$};
  \fill[black!12] (\x+1.5,-.5) rectangle (\x+2.5,5.48);
  \foreach \k in {0,1,2,3} \node at (\x+\k,5) {$\k$};
  \draw[black!60] (\x-.47,4.5) -- (\x+3.47,4.5);
  \draw[black!75] (\x-.47,-.5) -- (\x+3.47,-.5);
  \node at (\x+1.5,-1.13) {$\total$};
}
\node at (-1.6,5) {$k$};
\node[subhead] at (-1.6,-1.13) {Rows};
\newcommand{\ccwtrack}[3]{%
  \foreach \v [count=\j from 0] in {#3}{
    \def\emptycell{-}\ifx\v\emptycell
      \node[absent] at (#1+\j,#2) {--};
    \else\def\eventcell{E}\ifx\v\eventcell
      \node[absent] at (#1+\j,#2) {E};
    \else\def\censcell{C}\ifx\v\censcell
      \node[absent] at (#1+\j,#2) {C};
    \else\def\artcell{X}\ifx\v\artcell
      \node[absent] at (#1+\j,#2) {$\times$};
    \else\def\freecell{F}\ifx\v\freecell
      \node[absent] at (#1+\j,#2) {F};
    \else
      \node at (#1+\j,#2) {\v};
    \fi\fi\fi\fi\fi
  }}
\newcommand{\ccwpatient}[8]{%
  \node at (-1.6,#1) {(#2)};
  \ccwtrack{0}{#1}{#3}\ccwtrack{4.55}{#1}{#4}%
  \ccwtrack{9.6}{#1}{#5}\ccwtrack{14.15}{#1}{#6}%
  \ccwtrack{19.2}{#1}{#7}\ccwtrack{23.75}{#1}{#8}}
\ccwpatient{4}{a}{0,1,1,0}{1,1,1,1}{F,F,1,0}{1,0,-,-}{0,0,0,X}{0,X,-,-}
\ccwpatient{3}{b}{0,0,1,1}{1,1,1,1}{F,F,1,1}{1,1,0,-}{0,0,0,0}{0,0,X,-}
\ccwpatient{2}{c}{0,0,0,0}{1,1,1,1}{F,F,0,-}{1,1,1,1}{0,0,X,-}{0,0,0,0}
\ccwpatient{1}{d}{0,0,E,-}{1,1,E,-}{F,F,-,-}{1,1,-,-}{0,1,-,-}{0,1,-,-}
\ccwpatient{0}{e}{0,0,C,-}{1,0,-,-}{F,F,-,-}{1,1,-,-}{0,-,-,-}{0,-,-,-}
\foreach \x/\sym/\lab in {0.4/F/free decision,6.3/$\times$/artificial censoring,
  14.6/E/event,19.0/C/censoring,24.3/--/other}{
  \node[absent,subhead] at (\x,-2.5) {\sym};
  \node[subhead,anchor=base west] at (\x+.55,-2.5) [yshift=-.62ex] {\lab};
}
\end{tikzpicture}
\caption{How the five patients in Figure~\ref{fig:clones} contribute to
Examples~\ref{ex:original-fit} and~\ref{ex:clone-fit} and to the hazards
in \eqref{eq:estimator}. Column $k$ refers to decision $k$ and the interval from
time $k$ to $k+1$. Shading marks the deadline $m=2$. Each black 0 or 1
is an observed response and gives one row. Grey symbols mark cells with no
row. F is a free decision at which the clone belongs to the clone risk set
but supplies no adherence response. In the Original records panels, E and C
mark the first cell after the event and after censoring. In the
Weighted hazards panels, $\times$ marks the first cell after artificial
censoring, so that event indicators appear only where $\widehat w^g_{ik}>0$.}
\label{fig:rows}
\end{figure}

The two approaches extract different information from the same
decisions. The treatment regression learns from all~16, free or binding.
The adherence regression for strategy~1 uses only~5, because nothing an
untreated patient does before the deadline can violate the strategy. The
treatment model thus lets free decisions inform the weight at the
deadline through shared parameters, whereas the adherence model
estimates that weight from binding decisions alone.

The deadline is the only decision that enters both adherence
regressions. The responses there are complementary, $\chi_m^1=A_m$ and
$\chi_m^0=1-A_m$, and the same action sends the patient into one hazard
and out of the other, as for (b) and~(c). The scores $s_A^0$ and $s_A^1$
of the same individual are therefore
correlated, and the sandwich in Section~\ref{sec:theory} must be formed
from one stacked score per individual, not one per clone.

Free decisions carry no weight but still determine who is counted.
Until the deadline an untreated patient follows both strategies, so the
event of (d) belongs to both hazards. Once treatment starts, continuing
it is binding under strategy~1 even before~$m$, as for~(a). If treatment
were irreversible, these decisions would be structurally determined and
would enter neither the treatment nor the adherence regressions.
\end{example}

\section{Asymptotic linearity and the sandwich}\label{sec:theory}
In this section we derive the large-sample distribution of the estimated
risks and a standard error that requires no resampling. Recall the risks
$R^g$ in \eqref{eq:estimands}, the cumulative incidences of the event of
interest by time~$K$ under the weighted measures~$\Prob^g$, and their
estimators $\widehat R^g$ in \eqref{eq:estimator}. We collect them in the
vectors
\begin{equation*}
    R=(R^0,R^1)^\top\qquad\text{and}\qquad\widehat R=(\widehat R^0,\widehat R^1)^\top .
\end{equation*}

In Subsection~\ref{sec:influence-function} we show that, under regularity
conditions on the weight models, $\widehat R$ is asymptotically linear and
jointly normal. Its influence function is the sum of two terms: the first
is the influence function the estimator would have if the true weights
were known, and the second corrects for estimating them. A familiar
shortcut keeps only the first term, treating the fitted weights as known.
Since the two terms are correlated, this can overstate or understate the
variance.

In Subsection~\ref{sec:reduced} we estimate the covariance of $\widehat R$ by
the empirical covariance of the estimated influence functions, one
influence vector per individual, which combines both clones and equals
the sandwich estimator of the stacked estimating equations. It is
consistent, and it gives standard
errors for the risk difference and the risk ratio.

In Subsection~\ref{sec:ideal-bootstrap} we compare the sandwich with the
bootstrap in which the weight models are refitted in every resample. For
logistic weight models, as in Examples~\ref{ex:original-fit}
and~\ref{ex:clone-fit}, we show that the sandwich agrees to first order
with the ideal bootstrap covariance, the limit as the number $B$ of
resamples grows. This is a statement about covariances, which does not
follow from convergence in distribution of the bootstrap as established
in Theorem~7 of \citet{meah2026}. With $B$ fixed, a bootstrap standard
error carries additional Monte Carlo error of relative size about
$(2B)^{-1/2}$ that does not vanish as the sample grows. It also requires
$B$ refits, where the sandwich requires one fit and one linear solve.

\subsection{Asymptotic normality of the estimated risks}\label{sec:influence-function}
Consider patient~(c) in Figures~\ref{fig:clones} and~\ref{fig:rows}, who remains untreated at
the deadline. The clone assigned to strategy~1 leaves the risk sets at
that decision. The patient is nevertheless eligible at the deadline in
the sense of both Examples~\ref{ex:original-fit}
and~\ref{ex:clone-fit}, so the decision $A_m=0$ contributes a term to
the score and thereby changes the fitted weights of those who did
initiate. An individual thus affects $\widehat R$ in two ways: directly, through their
own terms in the weighted hazards \eqref{eq:estimator}, and indirectly,
through their term in the estimating equation \eqref{eq:nuisance-root}
that determines the fitted weights of everyone. The influence function
below has one term for each.

Let $\lambda=(\lambda^g_{ky})_{g,k,y}$ denote a generic vector
of $2K\lvert\mathcal Y\rvert$ hazards listed in a fixed order. Write $\lambda_0$ for its true value,
the vector of hazards in \eqref{eq:lambda-def}, and $\tau$ for the map
from a hazard vector to the two risks given there, so that
\begin{equation*}
    R=\tau(\lambda_0)\qquad\text{and}\qquad\widehat R=\tau(\widehat\lambda).
\end{equation*}
Let
\begin{equation*}
    d^g_k=\E[w^g_k]=\Prob^g(Y_k=0)
\end{equation*}
be the mean risk-set weight, where the last equality comes from
Theorem~\ref{thm:identification}(a). The $d_k^g$ are positive by the assumption of
Section~\ref{sec:estimation}. For one record define the \emph{weighted
residuals}
\begin{equation*}
    u^g_{ky}(O;\gamma,\lambda)
    =w^g_k(O;\gamma)\bigl(\Ind\{Y_{k+1}=y\}-\lambda^g_{ky}\bigr),\qquad\text{and}\qquad
    u=(u^g_{ky})_{g,k,y}.
\end{equation*}
A zero weight gives a zero contribution without evaluating an unobserved
outcome~$Y_{k+1}$. For given weights, the equation
$\sum_{i=1}^n u^g_{ky}(O_i;\gamma,\lambda)=0$ is linear in
$\lambda^g_{ky}$ and has the unique solution
\begin{equation}\label{eq:hazard-given-gamma}
    \lambda^g_{ky}=\frac{\sum_{i=1}^n w^g_k(O_i;\gamma)\Ind\{Y_{i,k+1}=y\}}
    {\sum_{i=1}^n w^g_k(O_i;\gamma)}
\end{equation}
whenever the denominator is positive. We set a hazard to zero when its
denominator vanishes; under the assumptions of Theorem~\ref{thm:main},
the probability that any denominator vanishes tends to zero.
With the true weights, which are obtained at $\gamma=\gamma_0$ for a correctly specified model,
\eqref{eq:hazard-id} gives
$\E[u^g_{ky}(O;\gamma_0,\lambda)]=d^g_k\{(\lambda_0)^g_{ky}-\lambda^g_{ky}\}$.
Since all $d^g_k$ are positive, $\lambda_0$ is the unique solution of
$\E[u(O;\gamma_0,\lambda)]=0$.

Let $\theta=(\gamma^\top,\lambda^\top)^\top$ and
$\theta_0=(\gamma_0^\top,\lambda_0^\top)^\top$. The estimator is computed
in two steps: the weight models give $\widehat\gamma$, and inserting
$\gamma=\widehat\gamma$ in \eqref{eq:hazard-given-gamma} gives the hazard
estimators $\widehat\lambda$ in \eqref{eq:estimator}. Equivalently,
$\widehat\lambda$ solves the estimating equations
$\sum_{i=1}^nu(O_i;\widehat\gamma,\lambda)=0$. The weights are smooth
functions of $\gamma$ (Assumption~\ref{ass:regular}(ii) below), so the
hazards in \eqref{eq:hazard-given-gamma} are smooth in $\gamma$, and the
risks are a smooth function of the hazards and hence of $\gamma$. The large-sample behavior of $\widehat R$ therefore
follows from two general facts about influence functions, which we state
first.

\paragraph{Two facts about influence functions.}
An estimator $\widehat\gamma$ of $\gamma_0\in\R^p$ is asymptotically linear
with influence function $\varphi_\gamma$ if $\E[\varphi_\gamma(O)]=0$,
$\E[\lVert\varphi_\gamma(O)\rVert^2]<\infty$ and
\begin{equation}\label{eq:gamma-al}
 \sqrt n(\widehat\gamma-\gamma_0)=\frac1{\sqrt n}\sum_{i=1}^n\varphi_\gamma(O_i)+o_P(1)
 \ \xrightarrow{d}\ N_p\bigl(0,\E[\varphi_\gamma\varphi_\gamma^\top]\bigr),
\end{equation}
where the limit follows from the central limit theorem. The same
definition applies to estimators of other parameters. Throughout, a dot
denotes the derivative of a function in its parameter argument.

The first fact is the $\delta$-method. If $t:\R^p\to\R^q$ is differentiable
at $\gamma_0$, with $q\times p$ derivative matrix $\dot t(\gamma_0)$, then
\begin{equation}\label{eq:fact-delta}
 \sqrt n\{t(\widehat\gamma)-t(\gamma_0)\}
 =\frac1{\sqrt n}\sum_{i=1}^n\dot t(\gamma_0)\varphi_\gamma(O_i)+o_P(1).
\end{equation}
Hence $t(\widehat\gamma)$ is asymptotically linear with influence function
$\dot t(\gamma_0)\varphi_\gamma$ and asymptotic covariance
$\dot t(\gamma_0)\E[\varphi_\gamma\varphi_\gamma^\top]\dot t(\gamma_0)^\top$.

The second fact concerns estimators computed in two steps. Suppose that
a second estimator $\widehat\beta$ solves $\sum_{i=1}^nm(O_i;\widehat\gamma,\beta)=0$
in $\beta$, with $\widehat\gamma$ plugged into the estimating function $m$.
Write $\mathcal M(\gamma,\beta)=\E[m(O;\gamma,\beta)]$, suppose that
$\mathcal M(\gamma_0,\beta_0)=0$, and let $\dot{\mathcal M}_\beta$ and
$\dot{\mathcal M}_\gamma$ denote the derivative matrices of $\mathcal M$
in $\beta$ and in $\gamma$ at $(\gamma_0,\beta_0)$. Under regularity
conditions, $\widehat\beta$ is asymptotically linear with influence function
\begin{equation}\label{eq:fact-twostep}
 -\dot{\mathcal M}_\beta^{-1}
 \bigl\{m(O;\gamma_0,\beta_0)+\dot{\mathcal M}_\gamma\,\varphi_\gamma(O)\bigr\}
\end{equation}
\citep[Section~6]{newey1994}. The first term,
$-\dot{\mathcal M}_\beta^{-1}m(O;\gamma_0,\beta_0)$, is the influence
function that $\widehat\beta$ would have if $\gamma_0$ were known. The second
term is due to estimating $\gamma_0$: it carries the influence function
$\varphi_\gamma$ of $\widehat\gamma$ into the second step through
$\dot{\mathcal M}_\gamma$, the sensitivity of the second-step equations
to~$\gamma$.

\paragraph{The weight models.}
For the weight equations \eqref{eq:nuisance-root}, write
\begin{equation*}
    \mathcal S(\gamma;P)=\E[s(O;\gamma)]\qquad\text{and}\qquad
    J=-\dot{\mathcal S}(\gamma_0;P)
\end{equation*}
for the mean estimating function and minus its derivative at
$\gamma_0$, a $p\times p$ matrix.

\begin{assumption}[Regular weight estimation]\label{ass:regular}
The following conditions hold for fixed $K$ and $p$, with $\nbhd$ a
compact convex neighborhood of $\gamma_0$ contained in the parameter
space $\Gamma\subseteq\R^p$.
\begin{enumerate}[label=(\roman*)]
    \item The weights at $\gamma_0$ are the true weights,
    $w^g_k(O;\gamma_0)=w^g_k$ almost surely, and $d^g_k>0$ for every
    $(g,k)$.
    \item For every $(g,k)$, the function
    $\gamma\mapsto w^g_k(O;\gamma)$ is almost surely continuously
    differentiable on $\nbhd$ with
    \begin{equation*}
        \sup_{\gamma\in\nbhd}\lVert\dot w^g_k(O;\gamma)\rVert\le M
    \end{equation*}
    for some envelope $M$ with $\E[M^2]<\infty$. Moreover,
    $\E[w^g_k(O;\gamma_0)^2]<\infty$.
    \item The function $\gamma\mapsto s(O;\gamma)$ is almost surely
    continuously differentiable on $\nbhd$ with
    \begin{equation*}
        \sup_{\gamma\in\nbhd}\lVert\dot s(O;\gamma)\rVert\le M
    \end{equation*}
    for some envelope $M$ with $\E[M^2]<\infty$. Moreover,
    $\E[\lVert s(O;\gamma_0)\rVert^2]<\infty$,
    $\mathcal S(\gamma_0;P)=0$ and $J$ is non-singular. The estimator
    $\widehat\gamma$ is a root of \eqref{eq:nuisance-root} in $\nbhd$, set to
    a fixed value in $\Gamma$ when there is none.
\end{enumerate}
\end{assumption}
Condition (iii) collects standard conditions for an estimator defined by
estimating equations, and they imply that $\widehat\gamma$ is consistent.
The bound on $\dot s$ gives $J=-\E[\dot s(O;\gamma_0)]$. Conditions (ii) and (iii) continue to hold when $\nbhd$ is made smaller.
Since $J$ is non-singular, we can and do take $\nbhd$ so small that, with
probability tending to one, \eqref{eq:nuisance-root} has exactly one root
in $\nbhd$, and this root converges in probability to $\gamma_0$. Hence $\widehat\gamma\to_P\gamma_0$.
When \eqref{eq:nuisance-root} has at most one root in $\Gamma$, as for the
concave log-likelihood of Example~\ref{ex:logistic-al}, $\widehat\gamma$ is
simply that root. Theorem~5.21 of \citet{vandervaart1998} then shows that
$\widehat\gamma$ is asymptotically linear as in \eqref{eq:gamma-al}, with
\begin{equation}\label{eq:ell-z}
 \varphi_\gamma(O)=J^{-1}s(O;\gamma_0),\qquad\text{so that}\qquad
 \sqrt n(\widehat\gamma-\gamma_0)\ \xrightarrow{d}\
 N_p\bigl(0,J^{-1}\E[ss^\top]J^{-\top}\bigr).
\end{equation}
Theorem~\ref{thm:main}(ii) below uses condition (iii) only through the
expansion \eqref{eq:gamma-al} with $\varphi_\gamma$ as in \eqref{eq:ell-z}. Its
conclusion therefore continues to hold if Assumption~\ref{ass:regular}(iii)
is replaced by \eqref{eq:gamma-al}, with the corresponding influence
function $\varphi_\gamma$ in \eqref{eq:main-if}.

\begin{example}[Logistic weight models]\label{ex:logistic-al}
Suppose that the logistic models of Section~\ref{sec:estimation} are
correctly specified and that the covariate vectors are bounded. Since
$\nbhd$ is compact, there is then an $\varepsilon>0$ such that, on eligible
rows, all modeled probabilities lie in $[\varepsilon,1-\varepsilon]$ for
every $\gamma\in\nbhd$. Hence Assumption~\ref{ass:regular}(ii) and (iii) hold when, for each
model, the components of the covariate vector are linearly independent
almost surely on the eligible rows, pooled over $k$; that is, when
$v^\top x_k=0$ almost surely on $\{k\in\mathcal T_A(O)\}$ for all $k$
implies $v=0$, and similarly for the other models. In Example~\ref{ex:original-fit}, the score
is $s=(s_A^\top,s_C^\top)^\top$ in \eqref{eq:score-a}
and~\eqref{eq:score-c}, the log-likelihood is concave, and $J$ is block
diagonal with blocks
\begin{equation*}
    J_A=\E\Bigl[\sum_{k\in\mathcal T_A(O)}p_k(1-p_k)\,x_kx_k^\top\Bigr]
    \qquad\text{and}\qquad
    J_C=\E\Bigl[\sum_{k\in\mathcal T_C(O)}c_k(1-c_k)\,z_kz_k^\top\Bigr],
\end{equation*}
evaluated at $\gamma_0$. The information identity $\E[ss^\top]=J$ holds,
so $\varphi_\gamma=J^{-1}s$ and
$\sqrt n(\widehat\gamma-\gamma_0)\xrightarrow{d}N_p(0,J^{-1})$.
With the adherence models of Example~\ref{ex:clone-fit}, $J$ is block
diagonal with one block for each of $\gamma_A^0$, $\gamma_A^1$ and
$\gamma_C$, and again $\varphi_\gamma=J^{-1}s$. A decision that is binding under
both strategies, such as the deadline in Example~\ref{ex:grace-fit},
enters both $s_A^0$ and $s_A^1$, so these scores are in general
correlated, $\E[ss^\top]\ne J$, and the limit has the sandwich form in
\eqref{eq:ell-z}.
\end{example}

\paragraph{Applying the two facts to the risks.}
The estimating equations $\sum_{i=1}^nu(O_i;\widehat\gamma,\lambda)=0$ for
the hazards are a second step of the kind described in the second fact, so that
\eqref{eq:fact-twostep} applies with $\beta=\lambda$ and $m=u$. Two
derivative matrices of $\E[u(O;\theta)]$ at $\theta_0$ are needed. The
derivative of $\E[u^g_{ky}]$ in $\lambda^g_{ky}$ is $-d^g_k$, and its
derivatives in the other hazards are zero. The derivative matrix in
$\lambda$ is therefore $-\Delta$, where $\Delta$ is the
$2K\lvert\mathcal Y\rvert\times 2K\lvert\mathcal Y\rvert$ diagonal matrix
with entry $d^g_k$ for each $(g,k,y)$. The derivative matrix in $\gamma$
is the $2K\lvert\mathcal Y\rvert\times p$ matrix $U$ with rows
\begin{equation}\label{eq:DB}
 U^g_{ky,\cdot}
 =\E\bigl[\dot w^g_k(O;\gamma_0)
       \{\Ind\{Y_{k+1}=y\}-\lambda^g_{ky}\}\bigr],
\end{equation}
where $\lambda^g_{ky}$ is the true hazard.
With $\gamma_0$ known, the hazard estimators are ratios of sample means
with influence function $\Delta^{-1}u(O;\theta_0)$. By \eqref{eq:fact-twostep},
the influence function of $\widehat\lambda$ is
$\Delta^{-1}\{u(O;\theta_0)+U\varphi_\gamma(O)\}$. By \eqref{eq:fact-delta}, applied to
$\widehat\lambda$ with $t=\tau$ and the $2\times 2K\lvert\mathcal Y\rvert$ derivative
matrix $T=\dot\tau(\lambda_0)$, the influence
function of $\widehat R=\tau(\widehat\lambda)$ is $T$ times this. With a single
event type, $T_{g,(g',k)}=\Ind\{g=g'\}\prod_{j\ne k}(1-\lambda^g_j)$.

The correction for estimated weights is therefore $G\varphi_\gamma$, with the
$2\times p$ sensitivity matrix
\begin{equation*}
    G=T\Delta^{-1}U.
\end{equation*}

\begin{theorem}[Influence function]\label{thm:main}
Suppose Assumption~\ref{ass:support} holds and let $R=R(P)$ be as in
\eqref{eq:estimands}.
\begin{enumerate}[label=(\roman*)]
\item \emph{Known weights.} Suppose $d^g_k>0$ and $\E[(w_k^g)^2]<\infty$
for every $(g,k)$. Let $\widetilde R$ be the estimator computed with the true
weights, and let $u_0$ be the vector of residuals evaluated at these
weights and $\lambda_0$. Then $\widetilde R\to_PR$ and
\begin{equation*}
    \sqrt n(\widetilde R-R)=\frac1{\sqrt n}\sum_{i=1}^n f(O_i)+o_P(1)
    \ \xrightarrow{d}\ N_2(0,V^{\mathrm{fix}}),\qquad
    V^{\mathrm{fix}}=\E[ff^\top],
\end{equation*}
with $f=T\Delta^{-1}u_0$.
\item \emph{Estimated weights.} Under Assumption~\ref{ass:regular},
$\widehat\lambda\to_P\lambda_0$, $\widehat R\to_PR$, and
\begin{equation}\label{eq:main-al}
    \sqrt n(\widehat R-R)=\frac1{\sqrt n}\sum_{i=1}^n\varphi(O_i)+o_P(1)
    \ \xrightarrow{d}\ N_2(0,V),\qquad V=\E[\varphi\varphi^\top],
\end{equation}
with
\begin{equation}\label{eq:main-if}
 \boxed{\quad
 \varphi(O)=\underbrace{T\Delta^{-1}u(O;\theta_0)}_{f(O)}
   +\underbrace{G\varphi_\gamma(O)}_{\text{correction}},
 \qquad G=T\Delta^{-1}U.\quad}
\end{equation}
Here $\varphi_\gamma=J^{-1}s(\,\cdot\,;\gamma_0)$ is the influence function
\eqref{eq:ell-z} of $\widehat\gamma$, so the correction is
$GJ^{-1}s(O;\gamma_0)$.
\end{enumerate}
\end{theorem}

The derivation above is the proof of part (ii) in outline.

Expanding $V=\E[\varphi\varphi^\top]$ with $\varphi=f+G\varphi_\gamma$ gives
\begin{equation*}
    V=V^{\mathrm{fix}}+G\,\E[\varphi_\gamma\varphi_\gamma^\top]G^\top
    +G\,\E[\varphi_\gamma f^\top]+\E[f\varphi_\gamma^\top]G^\top.
\end{equation*}
The second term is the asymptotic covariance of $\widehat\gamma$ in
\eqref{eq:gamma-al}, carried into the risks by $G$. The asymptotic law of
$\widehat\gamma$ does not enter $V$ through this term alone: the last two
terms are present because $f$ and $\varphi_\gamma$ are functions of the same
record. We index the entries of $V$ and $V^{\mathrm{fix}}$ by strategy
and write $V_{gg'}$ and $V^{\mathrm{fix}}_{gg'}$ for $g,g'\in\{0,1\}$.
The off-diagonal entry $V_{01}$ is non-zero in general, because each
individual contributes to both strategies and the weights of both are
fitted to the same individuals, and $V$ may be singular, because the two
entries of $\varphi$ may be linearly dependent. For a contrast given by a row vector $a\in\R^{1\times2}$,
\begin{equation*}
    a(V-V^{\mathrm{fix}})a^\top=\Var(aG\varphi_\gamma)+2\Cov(af,aG\varphi_\gamma).
\end{equation*}

The familiar fixed-weight calculation uses $\widehat R$ for the point
estimate but bases inference on $f$ alone, so it estimates
$V^{\mathrm{fix}}$ in place of $V$. It overstates the variance of the
contrast $a\widehat R$ when $\Cov(af,aG\varphi_\gamma)<-\Var(aG\varphi_\gamma)/2$ and
understates it when the reverse strict inequality holds.

\subsection{Computing standard errors}\label{sec:reduced}
All quantities in \eqref{eq:main-if} can be estimated from the original
fit. Set $\widehat\theta=(\widehat\gamma^\top,\widehat\lambda^\top)^\top$ and
$\widehat T=\dot\tau(\widehat\lambda)$. Form the sample matrices
\begin{align}
 \widehat d^g_k&=\frac1n\sum_{i=1}^n\widehat w^g_{ik},&
 \widehat\Delta&=\diag_{(g,k,y)}(\widehat d^g_k),\label{eq:empirical-d}\\
 \widehat J&=-\frac1n\sum_{i=1}^n\dot s(O_i;\widehat\gamma),&
 \widehat U^g_{ky,\cdot}&=\frac1n\sum_{i=1}^n
    \dot w^g_k(O_i;\widehat\gamma)(\Ind\{Y_{i,k+1}=y\}-\widehat\lambda^g_{ky}).\label{eq:empirical-jb}
\end{align}
Scale each row of $\widehat U$ by $1/\widehat d_k^g$ and premultiply by
$\widehat T$ to obtain $\widehat G=\widehat T\widehat\Delta^{-1}\widehat U$. The correction term requires the $2\times p$ matrix
$\widehat G_J=\widehat G\widehat J^{-1}$. We compute it without inverting $\widehat J$, by
solving the linear system $\widehat J^\top\widehat G_J^\top=\widehat G^\top$, whose
right-hand side has one column per strategy. This is done once, and the
same $\widehat G_J$ is used for all individuals. For each individual~$i$ compute
\begin{equation}\label{eq:empirical-if}
 \widehat\varphi_i=\underbrace{\widehat T\widehat\Delta^{-1}u(O_i;\widehat\theta)}_{\widehat f_i}
                 +\widehat G_Js(O_i;\widehat\gamma).
\end{equation}
We estimate $V$ by the empirical covariance matrix
of these vectors,
\begin{equation}\label{eq:empirical-V}
 \widehat V=\frac1n\sum_{i=1}^n(\widehat\varphi_i-\overline{\widehat\varphi})
    (\widehat\varphi_i-\overline{\widehat\varphi})^\top,\qquad\text{with $\overline{\widehat\varphi}=\frac1n\sum_{i=1}^n \widehat\varphi_i$}.
\end{equation}
When $\widehat\gamma$ solves $\sum_i s(O_i;\widehat\gamma)=0$ (eq.~\eqref{eq:nuisance-root}) the average
$\overline{\widehat\varphi}$ is exactly zero, in line with $\E[\varphi]=0$, and
the centering in \eqref{eq:empirical-V} thus has no effect. We keep it
because $\overline{\widehat\varphi}$ can be non-zero when no exact root exists,
and because the centered form is exactly the bootstrap covariance of
the linear term in Section~\ref{sec:ideal-bootstrap}.

\begin{theorem}[Consistency of the empirical covariance]\label{thm:sandwich}
Under the conditions of Theorem~\ref{thm:main}(ii), the matrices
$\widehat\Delta$ and $\widehat J$ are invertible with probability tending to
one, and $\widehat V\to_P V$.
\end{theorem}

Since $\widehat R$ is approximately $N_2(R,V/n)$ in large samples by
Theorem~\ref{thm:main}(ii), we use $\widehat V/n$ as the estimated
covariance matrix of $\widehat R$. The square roots of its diagonal
entries are the standard errors of $\widehat R^0$ and $\widehat R^1$.

Each $\widehat\varphi_i$ is the same linear map of the stacked estimating
function evaluated at $\widehat\theta$, so $\widehat V$ is identical to the
sandwich (bread--meat) estimator of the stacked system, and we also
call it the \emph{sandwich}. The calculation above requires a solve of dimension
$p$ even when the number of hazards is large.

\paragraph{Contrasts.} In practice we want standard errors and
confidence intervals for contrasts of the two risks. Such a contrast has
the form $t(R)$ for a scalar function $t$, for instance
$t(R)=R^1-R^0$ for the risk difference and $t(R)=\log(R^1/R^0)$ for the
log risk ratio, and we estimate it by $t(\widehat R)$. Suppose that $t$ is
continuously differentiable in a neighborhood of $R$, with derivative
$\dot t$ written as a row vector. It then follows immediately from~\eqref{eq:fact-delta} and~\eqref{eq:main-al} that $t(\widehat R)$ has influence function $\varphi_t=\dot t(R)\varphi$ and
asymptotic variance $\sigma_t^2=\dot t(R)V\dot t(R)^\top$. By
Theorem~\ref{thm:sandwich} and the continuity of~$\dot t$, the estimator
\begin{equation*}
 \widehat\sigma_t^2=\dot t(\widehat R)\widehat V\dot t(\widehat R)^\top
\end{equation*}
is consistent for $\sigma_t^2$. It is also the empirical variance, with
divisor $n$, of the values $\dot t(\widehat R)\widehat\varphi_i$. The standard
error of $t(\widehat R)$ is $\widehat\sigma_t/\sqrt n$, and if $\sigma_t^2>0$, the
Wald interval
\begin{equation}\label{eq:wald}
 t(\widehat R)\pm z_{1-\alpha/2}\,\frac{\widehat\sigma_t}{\sqrt n}
\end{equation}
has asymptotic coverage $1-\alpha$, where $z_{1-\alpha/2}$ is the
standard normal quantile.

For the \emph{risk difference}, $\dot t(R)=(-1,1)$, so
\begin{equation}\label{eq:RD-if}
 \varphi_{\mathrm{RD}}=\varphi^1-\varphi^0\qquad\text{and}\qquad
 \sigma_{\mathrm{RD}}^2=V_{11}+V_{00}-2V_{01}.
\end{equation}
The interval \eqref{eq:wald} becomes
\begin{equation*}
 \widehat R^1-\widehat R^0\pm z_{1-\alpha/2}
 \sqrt{\frac{\widehat V_{11}+\widehat V_{00}-2\widehat V_{01}}{n}}.
\end{equation*}

For the \emph{risk ratio} we work on the log scale and assume
$R^0,R^1>0$. Then $\dot t(R)=(-1/R^0,1/R^1)$ and
\begin{equation}\label{eq:logRR-if}
 \varphi_{\log\mathrm{RR}}=\frac{\varphi^1}{R^1}-\frac{\varphi^0}{R^0},
 \qquad
 \sigma_{\log\mathrm{RR}}^2=\frac{V_{11}}{(R^1)^2}+\frac{V_{00}}{(R^0)^2}
   -\frac{2V_{01}}{R^0R^1}.
\end{equation}
When both estimated risks are positive, exponentiating the endpoints of \eqref{eq:wald} gives the
interval
\begin{equation*}
 \frac{\widehat R^1}{\widehat R^0}
 \exp\Bigl(\pm z_{1-\alpha/2}\,
 \frac{\widehat\sigma_{\log\mathrm{RR}}}{\sqrt n}\Bigr),\qquad\text{where $\widehat\sigma_{\log\mathrm{RR}}^2=\frac{\widehat V_{11}}{(\widehat R^1)^2}+\frac{\widehat V_{00}}{(\widehat R^0)^2}
   -\frac{2\widehat V_{01}}{\widehat R^0\widehat R^1}$},
\end{equation*}
for the risk ratio.

\begin{remark}[More strategies and treatment values]\label{rem:several-inference}
\emph{Several strategies.} Suppose we compare a finite set $\mathcal G$ of
strategies, such as several grace periods. Then $R$, $\widehat R$ and
$\varphi$ have one entry for each $g\in\mathcal G$, and $V$ is a
$\lvert\mathcal G\rvert\times\lvert\mathcal G\rvert$ matrix.
Theorems~\ref{thm:main} and~\ref{thm:sandwich} hold without further
changes. In the computation, the system
$\widehat J^\top\widehat G_J^\top=\widehat G^\top$ has $\lvert\mathcal G\rvert$
right-hand sides instead of two. The difference $\widehat R^g-\widehat R^{g'}$
between any two strategies has asymptotic variance
$V_{gg}+V_{g'g'}-2V_{gg'}$, so a single matrix $\widehat V$ gives the
standard errors of all pairwise comparisons.

\emph{Several treatment values.} Suppose $A_k$ takes values in a finite
set $\mathcal A$ containing a reference value~$0$, so that
$\mathcal A_k^g(h)\subseteq\mathcal A$. The logistic treatment model in
\eqref{eq:logistic-models} can then be replaced by the multinomial model
\begin{equation*}
 p_k(a\mid H_k;\gamma_A)=
 \frac{\exp(x_k^\top\gamma_{A,a})}
      {\sum_{b\in\mathcal A}\exp(x_k^\top\gamma_{A,b})},
 \qquad\text{for $a\in\mathcal A$},\qquad\text{and}\qquad \gamma_{A,0}=0,
\end{equation*}
whose score has one block
$\sum_{k\in\mathcal T_A(O)}x_k\bigl(\Ind\{A_k=a\}-p_k(a\mid H_k;\gamma_A)\bigr)$
for each $a\in\mathcal A\setminus\{0\}$. The adherence probability $\pi_k^g$ is still the sum
\eqref{eq:pi} over the admissible values. Alternatively, the adherence
models in Example~\ref{ex:clone-fit} can be used as they stand, since
the response $\chi_k^g$ remains binary, but they must be fitted at every
decision where some value is inadmissible, and not only at binding
decisions. In both cases only $s$ and the weights change, and the
theorems apply under Assumption~\ref{ass:regular}.
\end{remark}

\subsection{The sandwich and the ideal bootstrap}\label{sec:ideal-bootstrap}
How close is the sandwich standard error in Section~\ref{sec:reduced}
to the standard error we would obtain with an unlimited number of
bootstrap samples?

In the individual-level bootstrap we draw $n$ individuals with replacement.
Each draw carries the entire record, including both clones. We refit
all weight models and recompute the two risks to obtain $\widehat R^*$.
Write $\E^*$, $\Cov^*$ and $\Var^*$ for expectation, covariance and variance conditional on
the observed records. For fixed data, the sample covariance of $B$
independent bootstrap estimates converges as $B\to\infty$ to the
\emph{ideal bootstrap covariance} $\Cov^*(\widehat R^*)$.

Let $N_i^*$ count the draws of individual $i$. The expansion
\begin{equation*}
    \sqrt n(\widehat R^*-\widehat R)
    =\underbrace{\frac1{\sqrt n}\sum_{i=1}^n(N_i^*-1)\widehat\varphi_i}_{\mathcal L_n^*}
    + \varepsilon_n^*,\qquad\text{where}\qquad \Cov^*(\mathcal L_n^*)=\widehat V,
\end{equation*}
shows where the sandwich enters. The covariance identity is exact
for every sample by the multinomial law of the counts
\citep{efron1979,efron1981}. Thus the entire difference between
$n\Cov^*(\widehat R^*)$ and $\widehat V$ comes from the variance of $\varepsilon_n^*$
and its covariance with $\mathcal L_n^*$.

Once $\mathcal L_n^*$ has a conditional normal limit, the same limit
holds for the full statistic if $\varepsilon_n^*$ vanishes in conditional
probability (see \citealp{meah2026}). A rare resample
can still make a substantial contribution to the conditional second
moment \citep{hahnliao2021}. For logistic weight models we show that
$\E^*\lVert\varepsilon_n^*\rVert^2=O(n^{-1})$ for almost every sequence of records, including resamples on which the logistic
regression exhibits separation or a risk set is empty. Let $Q_n(\gamma)=\sum_{i=1}^n q(O_i;\gamma)$ be the sum of the logistic
log-likelihoods in Example~\ref{ex:original-fit} or~\ref{ex:clone-fit}, so
that $\dot q=s^\top$, and let $Q_n^*(\gamma)=\sum_{i=1}^n N_i^*q(O_i;\gamma)$.
In this subsection $\widehat\gamma$ and $\widehat\gamma^*$ maximize $Q_n$ and
$Q_n^*$ over a compact convex set $\Gamma\subseteq\R^p$. Maximizers exist even
under separation. If there are several, we select one by a fixed measurable
rule, the same for $Q_n$ and $Q_n^*$. As before, a hazard with zero
denominator is set to zero. Thus $\widehat R^*$ is defined on every resample.
Under the conditions below, $\widehat\gamma$ is with probability tending to one
the root in Assumption~\ref{ass:regular}(iii), so
Theorems~\ref{thm:main} and~\ref{thm:sandwich} apply.

\begin{theorem}[Ideal bootstrap covariance]\label{prop:ideal}
Assume positive event-free probabilities $d_k^g>0$ and Assumption~\ref{ass:support} (as in Section~\ref{sec:estimation}). Suppose the weights are fitted by the logistic models of
Example~\ref{ex:original-fit} or Example~\ref{ex:clone-fit}, and that
\begin{enumerate}[label=(\roman*)]
\item the models are correctly specified, with true parameter $\gamma_0$ in
the interior of~$\Gamma$, so that $w_k^g(O;\gamma_0)=w_k^g$ almost surely,
\item the covariate vectors are bounded, and
\item $J$ is non-singular.
\end{enumerate}
Then, for almost every sequence of records,
\begin{equation*}
    \widehat V\to V,\qquad\bigl\lVert n\Cov^*(\widehat R^*)-\widehat V\bigr\rVert=O(n^{-1/2}),
\end{equation*}
and, for every fixed row vector $a\in\R^{1\times2}$ with $aVa^\top>0$,
\begin{equation*}
    \frac{\Var^*(a\widehat R^*)}{a\widehat Va^\top/n}\to1.
\end{equation*}
\end{theorem}
Correct specification is not essential. Write
$d_k^g(\gamma)=\E[w_k^g(O;\gamma)]$, so that $d_k^g(\gamma_0)=d_k^g$ under~(i).
The theorem continues to hold if (i) is replaced by the requirements that
$\mathcal S(\gamma_0;P)=0$ at an interior point $\gamma_0$ of $\Gamma$ and
$d_k^g(\gamma_0)>0$ for all $(g,k)$, with $V$ as in
Remark~\ref{rem:misspecified}.

For the risk difference take $a=(-1,1)$. The ideal bootstrap and
sandwich standard errors then have ratio tending to one whenever the
risk difference has positive asymptotic variance. The joint covariance matrix can be singular. For a log risk ratio,
zero risks on some resamples require an explicit convention.

\paragraph{What a finite number of resamples adds.}
Let $\widehat{\mathrm{se}}_B$ be the sample standard deviation of
$B\ge2$ independent bootstrap values $a\widehat R^*$, with variance
divisor $B-1$, and let $\widehat{\mathrm{se}}_{\rm sw}=
(a\widehat V a^\top/n)^{1/2}$. Under Theorem~\ref{prop:ideal}, with
$aVa^\top>0$, $B$ fixed, and $n\to\infty$, we have,
almost surely, conditionally on the records,
\begin{equation*}
    \frac{\widehat{\mathrm{se}}_B}{\widehat{\mathrm{se}}_{\rm sw}}
 \ \xrightarrow{d}\ \biggl(\frac{\chi^2_{B-1}}{B-1}\biggr)^{1/2}.
\end{equation*}
Thus even in a very large cohort, $B=200$ leaves about $5\%$ relative
Monte Carlo variation in a bootstrap standard error. Increasing $B$
reduces this variation at the cost of more fits.

\begin{remark}[Misspecified weight models]\label{rem:misspecified}
With misspecified models, define $R$ by \eqref{eq:lambda-def} using
$\lambda^g_{ky}=\E[w^g_k(O;\gamma_0)\Ind\{Y_{k+1}=y\}]/d_k^g(\gamma_0)$.
Theorems~\ref{thm:main}(ii) and~\ref{thm:sandwich} still apply if
we drop the true-weight requirement in Assumption~\ref{ass:regular}(i),
require $d_k^g(\gamma_0)>0$, and use $\Delta(\gamma_0)=\diag_{(g,k,y)}(d_k^g(\gamma_0))$
in place of $\Delta$ throughout.
The two covariance estimators can therefore agree even when the
modeled weights yield a different risk from the intended one.
\end{remark}

\end{document}